\documentclass[runningheads]{llncs}
\usepackage[T1]{fontenc}
\usepackage{lmodern}
\usepackage[utf8]{inputenc}
\usepackage{amsmath,amssymb,booktabs,graphicx,tabularx,array,microtype}
\usepackage{algorithm,algpseudocode,float,placeins}
\usepackage{tikz,xcolor,adjustbox,longtable}
\usepackage[hidelinks,breaklinks=true]{hyperref}
\usetikzlibrary{arrows.meta,positioning,fit,backgrounds}
\hypersetup{hidelinks}
\newcommand{\Ind}{\mathbf{1}}
\newcommand{\proofref}[1]{\par\noindent\textit{Proof: }\hyperref[#1]{\textcolor{black}{Appendix~\ref*{#1} (p.~\pageref*{#1})}}.\par\smallskip}
\newcommand{\sectionproofref}[1]{\par\noindent\textit{Proof: }\hyperref[#1]{\textcolor{black}{Appendix~\ref*{#1} (p.~\pageref*{#1})}}.\nobreak\hfill\mbox{$\square$}\par\smallskip}
\let\originalthebibliography\thebibliography
\let\originalendthebibliography\endthebibliography
\renewenvironment{thebibliography}[1]{\originalthebibliography{#1}\fontsize{8}{9.2}\selectfont\setlength{\itemsep}{1.5pt plus .3pt}}{\originalendthebibliography}
\title{SEF-DG: Learning Additional Incident Discovery for Budgeted Security Alert Triage}
\titlerunning{Learning Additional Incident Discovery for Alert Triage}
\author{
Chulmin Park\inst{1} \and
Sein Jang\inst{1} \and
Sattarov Otabek\inst{2} \and
Jaeyoung Choi\inst{2}\thanks{Corresponding author. Email: jychoi19@gachon.ac.kr}
}
\authorrunning{C. Park et al.}
\institute{
Toss Securities Co., Ltd, Security Engineering Team, Republic of Korea
\and
School of Computing, Gachon University, Republic of Korea
}

\begin{document}
\renewcommand{\topfraction}{.92}
\renewcommand{\bottomfraction}{.8}
\renewcommand{\textfraction}{.08}
\renewcommand{\floatpagefraction}{.9}
\setcounter{topnumber}{3}
\maketitle\raggedbottom
\begin{abstract}
Security alert triage must allocate limited reviews across distinct incidents, yet relevance ranking can repeatedly select evidence from the same incident. Similarity penalties and fixed grouping address redundancy indirectly: neither explicitly predicts whether another review will reveal a previously unrepresented positive incident. We propose SEF-DG, a state-conditioned selector that learns this additional-discovery value directly. Historical incident identities provide action-level supervision, while deployment requires only observable alert metadata and comparisons with the selected set, without incident-label feedback. Organization-cross-fitted relevance scores support gain learning, and a historically selected mixture combines predicted discovery with maximal marginal relevance (MMR). Our analysis connects the learning target to conditional incident-coverage marginals and bounds selection utility under marginal prediction error, candidate omission and target mismatch. On 217,189 curated GUIDE alerts from 1,043 held-out organizations, SEF-DG achieves .8872 incident recall versus MMR's .8854 at ten daily reviews. Comparisons with five external selector families show competitive performance.
In a paired synthetic streaming adaptation, adding past and current rule-count features to the gain model improves incident recall by 2.8 percentage points and reduces mean capped time to first review by 0.27 minutes.
\end{abstract}
\section{Introduction}
\begin{figure}[t!]\centering
\includegraphics[width=.9\textwidth]{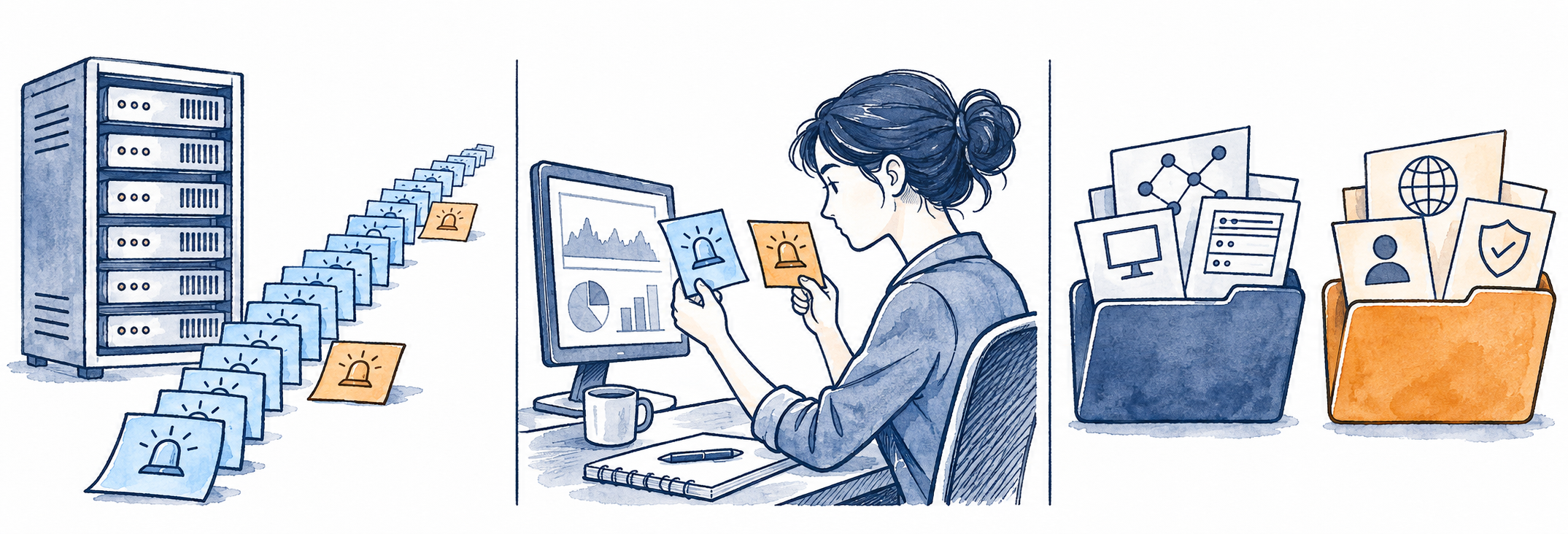}
\caption{\textbf{Left:} Repeated alerts from incident A (blue) obscure sparse alerts from incident B (orange). \textbf{Center:} After reviewing a blue alert, the analyst selects an orange one. \textbf{Right:} The two reviews reach distinct incidents. Colors indicate incident identity only to the reader.}
\label{fig:motivation}
\end{figure}

Security operations centers receive more alerts than analysts can investigate~\cite{Vielberth2020,Tariq2025AlertFatigue}. A burst of high-priority alerts from one incident can consume several review slots while early evidence of another incident remains scattered across low-priority rules. Figure~\ref{fig:motivation} illustrates the decision facing an analyst with two reviews. Once the first review has reached incident A, another alert from A may be highly relevant, yet a weaker alert from B could uncover a second incident. This setting raises two questions. \emph{Given the alerts already selected, which remaining alert is most likely to reveal a previously unrepresented positive incident? Can evidence dispersed across rules bring that incident's first review forward under the same budget?}

Existing selectors address parts of this problem. Relevance ranking estimates how likely an alert is to belong to a positive incident, so several alerts from the same incident can all receive high scores. Maximal marginal relevance (MMR)~\cite{carbonell1998mmr} discounts candidates similar to earlier selections, while entity- or time-based grouping treats shared attributes as evidence of redundancy. Both approaches depend on how closely observable similarity tracks incident identity. One incident may span different entities and detection rules, and two distinct incidents may produce alerts with similar metadata.

In this paper, we propose \emph{SEF-DG}, which learns the probability that reviewing a candidate will add a distinct positive incident to the selected set. Its training label depends on the selection state. An alert from a positive incident has label one while that incident is unrepresented and label zero once another selected alert represents it. Historical incident identities allow us to construct both examples from the same queue. We train the gain model with organization-cross-fitted relevance scores and observable comparisons between each candidate and the selected alerts. At deployment, the selector combines predicted gain with MMR and updates the selection state after each choice using alert metadata alone.
Weak signals enter the same decision through the evidence available at review time. Frequency summarizes recent activity for an entity, SNR measures how far that activity rises above its background level, and Entropy describes how the activity is distributed across detection rules. For example, several low-priority rules firing on a usually quiet entity may warrant an initial investigation. Once a related alert has been selected, another alert carrying the same pattern may contribute little additional coverage. Providing both the rule history and the selected-set state lets the gain model distinguish these two situations.

The conditional mean of the training label equals the expected gain in distinct-incident coverage, even when alert memberships and grades are dependent. This identity yields bounds for score error, candidate omission and target mismatch. We also give conditions under which evidence across rules brings an affected entity within budget and the SEF-DG mixture selects a revealing alert next.
On 217,189 GUIDE alerts from 1,043 held-out organizations~\cite{freitas2025guide}, SEF-DG achieves .8872 incident recall versus .8854 for MMR at ten daily reviews. The corrected interval for the difference includes zero. In 1,000 paired synthetic streams, adding Frequency, SNR and Entropy raises recall from 95.23\% to 98.03\% and reduces mean capped time to first review from 1.461 to 1.189 minutes.

Our main contributions are threefold.
(i) We construct a training target that identifies whether a candidate alert adds a positive incident absent from the selected set. SEF-DG learns this target from historical incident identities and uses observable alert features to update its ranking after each selection.
(ii) We show that the conditional mean of the training target equals the expected gain in distinct-incident coverage. We bound the effects of score error and candidate omission, and derive sufficient conditions for dispersed rule evidence and the learned SEF-DG score to bring an incident within the review budget.
(iii) 
We compare SEF-DG with five external selector families and isolate the contribution of Frequency, SNR and Entropy by fitting the same gain model with and without these features. Held-out GUIDE queues measure distinct-incident coverage, while controlled streams with known onsets also measure how early the first revealing alert reaches review.
\section{Related Work and Positioning}
\noindent\textbf{(a) Contextual security alert triage.}
Vielberth et al.~\cite{Vielberth2020} review SOC structures and operational constraints, motivating explicit prioritization under limited attention. The authors of NoDoze~\cite{Hassan2019NoDoze} develop provenance-based threat-alert triage, while the authors of DeepCASE~\cite{deepcase} learn event context with analyst feedback. SLEUTH and HOLMES reconstruct attack scenarios from system dependencies~\cite{sleuth,holmes}; KAIROS, FLASH and MAGIC learn provenance representations for detection and investigation~\cite{kairos,flash,magic}. The authors of NODLINK, ORTHRUS and TAPAS address investigation quality, attribution or online efficiency~\cite{nodlink,orthrus,tapas}. SEF-DG instead selects alerts from a curated metadata queue under a fixed review count, without deployed analyst feedback. These differences in telemetry and interaction preclude treating the full systems as equal-information numerical baselines (Appendix~\ref{app:position}).

\medskip
\noindent\textbf{(b) Relevance, diversification and discovery learning.}
Friedman~\cite{friedman2001} develops gradient boosting, which supplies our standard relevance predictor. Relevance alone does not capture whether an alert adds a previously unrepresented incident. Carbonell and Goldstein~\cite{carbonell1998mmr} introduce MMR to balance relevance and selected-item similarity, while Lin and Bilmes~\cite{lin2011submodular} study submodular summarization objectives, including facility-location coverage. Chen et al.~\cite{chen2018dpp} develop fast greedy determinantal MAP inference; Borodin et al.~\cite{borodin2017maxsum} analyze Max-Sum diversification; and Gonzalez~\cite{gonzalez1985} develops farthest-first clustering. We adapt these selection principles to shared alert features, without transferring their surrogate guarantees to incident recall. Ross et al.~\cite{ross2013contextual} establish contextual submodular-policy learning. Our distinction is a historical action target for additional positive-incident discovery, combined with observable selection state and a fixed MMR mixture; we do not inherit their online no-regret guarantee.

\medskip
\noindent\textbf{(c) Security-learning evaluation.}
Sommer and Paxson~\cite{sommer} discuss practical limitations of machine learning for intrusion detection, and Arp et al.~\cite{arp} identify methodological pitfalls in security-learning evaluation. Saito and Rehmsmeier~\cite{pr} examine precision--recall evaluation under class imbalance, but classification and distinct-incident discovery use different denominators. Freitas et al.~\cite{freitas2025guide} provide the GUIDE production-alert resource used here. We evaluate organization-disjoint samples at matched review counts and report paired uncertainty and state controls. This separation reduces identity overlap but does not remove shared campaigns or create an independent source corpus. Curation, inherited grades and retrospective batching remain limitations, and the conditional theoretical bounds do not certify the fitted model's marginal error.
\section{Model and Problem Formulation}\label{sec:problem}
In this section, we model security alert triage as budgeted incident coverage: a selector allocates limited investigations to discover distinct positive incidents, whose identities and grades are unavailable at selection time. 

\subsection{Budgeted Incident-Coverage Model}\label{sec:model}
Consider a finite, completed organization/day queue. Let $\Omega$ be all available alerts, $V\subseteq\Omega$ the candidate support, $n=|V|$ its size, and $k\ge1$ the daily investigation cap. The selector chooses $S\subseteq V$ with $|S|\le k$. Each alert $i$ belongs to a latent incident $c_i$ with grade $Y_i\in\{0,1\}$, where one denotes a positive incident. Alerts belonging to the same retained incident share its grade. Here ``latent'' means that the selector does not observe the incident identity or grade; historical annotations provide supervision and evaluation outcomes only.
Let $X$ collect observable queue metadata and available fitted models. Metadata include released timestamps, detector/title/category, evidence types and anonymized device/account/IP sets. Alert $i$ has a relevance estimate $\hat r_i\in[0,1]$ and a nonnegative, unit-normalized metadata vector $x_i\in\mathbb R_{\ge0}^{d}$, where $d$ is the feature dimension. The base predictor receives the unnormalized hashed vector. Entity identifiers enter observable equality or overlap comparisons; incident IDs, grades, remediation actions and final verdicts are excluded from deployed features.

The realized utility of a selection is its distinct positive-incident coverage:
\begin{equation}
 C(S)=\big|\{c_i:i\in S,\ Y_i=1\}\big|.
 \label{eq:coverage}
\end{equation}
Multiple selected alerts from one positive incident contribute one. Conditioning on $X$ gives expected coverage and the value of an additional selection:
\begin{equation}
 f(S)=\mathbb E\big(C(S)\mid X\big),\qquad
 d_i(S)=f(S\cup\{i\})-f(S),\quad i\in V\setminus S.
 \label{eq:conditional}
\end{equation}
The marginal $d_i(S)$ depends on the selected set because another alert from an already represented incident adds no realized coverage. Incident memberships and grades may be dependent; no independent-evidence noisy-OR assumption defines $f$.
Selection proceeds using observable metadata only, without incident-label or analyst-verdict feedback between choices. Models and parameters remain fixed during evaluation. Thus the selector predicts additional discovery rather than observing it during allocation. Prediction-error conditions required by later theoretical results are not blanket assumptions about the fitted models.

\subsection{Problem Formulation}\label{sec:formulation}
The conditional benchmark is to maximize expected incident discovery under the shared investigation cap:
\begin{equation}
 S_V^*\in\arg\max_{S\subseteq V,\ |S|\le k} f(S).
 \label{eq:selection_problem}
\end{equation}
Because $f$ depends on unobserved incident assignments and grades, it is not directly available to the selector. We therefore learn an additional-discovery value from historical selected sets and incident annotations. The historical action target is
\begin{equation}
 Z_i(S)=\Ind\{Y_i=1,\ c_i\notin\{c_h:h\in S\}\},
 \qquad i\in V\setminus S,
 \label{eq:dgtarget}
\end{equation}
where $\Ind\{E\}$ is the indicator of event $E$. The target equals one when the candidate belongs to a positive incident absent from the selected set. Historical labels construct this target only during training; deployment updates metadata-based state and predicts its value without accessing incident outcomes.
Experiments use $V=\Omega$ after curation and return exactly $K=\min(k,n)$ alerts. No critical reservation, outside-support inspection or early-stopping penalty is activated, so these results address the all-support selection core. The model concerns conditional queue utility; Section~\ref{sec:metrics} distinguishes it from realized period-level evaluation outcomes.

\section{SEF-DG: State-Conditioned Discovery Learning}\label{sec:method}
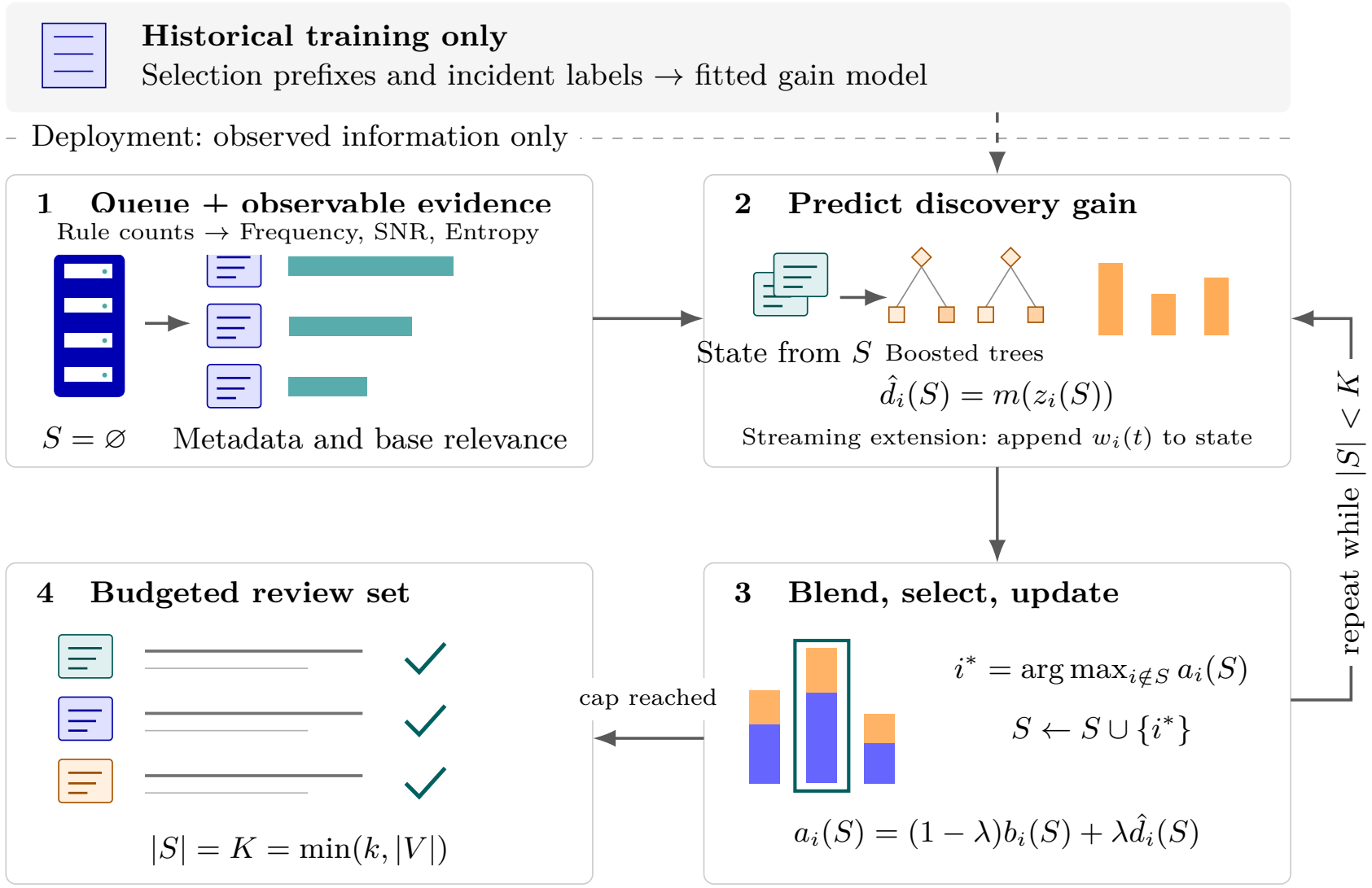
\begin{figure}[t!]\centering
\resizebox{.92\textwidth}{!}{
\begin{tikzpicture}[>=Latex,font=\small,
 flow/.style={->,draw=black!65,line width=.85pt},
 panel/.style={rounded corners=3pt,draw=black!20,fill=white},
 pics/card/.style args={#1}{code={
  \draw[rounded corners=1pt,draw=#1!65!black,fill=#1!12] (0,0) rectangle (.56,.45);
  \draw[#1!60!black,line width=.65pt] (.1,.31)--(.45,.31);
  \draw[#1!60!black,line width=.65pt] (.1,.2)--(.39,.2);
  \draw[#1!60!black,line width=.65pt] (.1,.1)--(.3,.1);}}]
\path[rounded corners=3pt,fill=black!4] (0,4.05) rectangle (13.4,5.2);
\draw[fill=blue!12,draw=blue!55!black] (.38,4.31) rectangle (1.04,4.98);
\foreach \y in {4.48,4.66,4.84}{\draw[blue!60!black] (.5,\y)--(.91,\y);}
\node[anchor=west,font=\bfseries] at (1.3,4.83) {Historical training only};
\node[anchor=west,font=\footnotesize] at (1.3,4.42) {Selection prefixes and incident labels $\rightarrow$ fitted gain model};
\draw[dashed,black!40] (0,3.78)--(13.4,3.78);
\node[anchor=west,font=\footnotesize,fill=white] at (.15,3.78) {Deployment: observed information only};
\path[panel] (0,.35) rectangle (6.12,3.4);
\path[panel] (7.28,.35) rectangle (13.4,3.4);
\path[panel] (7.28,-4) rectangle (13.4,-.65);
\path[panel] (0,-4) rectangle (6.12,-.65);
\node[anchor=west,font=\bfseries] at (.2,3.08) {1\quad Queue + observable evidence};
\node[anchor=west,font=\bfseries] at (7.48,3.08) {2\quad Predict discovery gain};
\node[anchor=west,font=\bfseries] at (7.48,-.98) {3\quad Blend, select, update};
\node[anchor=west,font=\bfseries] at (.2,-.98) {4\quad Budgeted review set};
\draw[rounded corners=2pt,fill=blue!70!black,draw=none] (.5,1.08) rectangle (1.24,2.57);
\foreach \y in {1.24,1.6,1.96,2.32}{\draw[fill=white,draw=none] (.61,\y) rectangle ++(.5,.15);\fill[teal!70] (1.03,\y+.07) circle (.025);}
\draw[flow] (1.45,1.85)--(1.93,1.85);
\foreach \y/\w in {2.23/1.72,1.6/1.28,.97/.82}{\pic at (2.1,\y) {card=blue};\path[fill=teal!65] (2.95,\y+.12) rectangle ++(\w,.2);}
\node[font=\footnotesize] at (.82,.65) {$S=\varnothing$};
\node[font=\footnotesize] at (3.8,.65) {Metadata and base relevance};
\node[font=\scriptsize,fill=white] at (3.05,2.79) {Rule counts $\to$ Frequency, SNR, Entropy};
\pic at (7.8,1.93) {card=teal};\pic at (8.01,2.13) {card=teal};
\node[font=\footnotesize] at (8.12,1.55) {State from $S$};
\draw[flow] (8.7,2.12)--(9.2,2.12);
\foreach \x in {9.55,10.48}{
 \draw[orange!65!black,fill=orange!15] (\x,2.64)--(\x+.1,2.54)--(\x,2.44)--(\x-.1,2.54)--cycle;
 \draw[black!45] (\x,2.44)--(\x-.26,2.02);
 \draw[black!45] (\x,2.44)--(\x+.26,2.02);
 \filldraw[draw=orange!65!black,fill=orange!15] (\x-.34,1.86) rectangle (\x-.18,2.02);
 \filldraw[draw=orange!65!black,fill=orange!35] (\x+.18,1.86) rectangle (\x+.34,2.02);}
\node[font=\scriptsize] at (10,1.55) {Boosted trees};
\foreach \x/\h in {11.4/.75,11.95/.43,12.5/.6}{\path[fill=orange!65] (\x,1.73) rectangle ++(.25,\h);}
\node[font=\footnotesize] at (10.34,1.12) {$\hat d_i(S)=m(z_i(S))$};
\node[font=\scriptsize] at (10.34,.65) {Streaming extension: append $w_i(t)$ to state};
\foreach \x/\h/\v in {7.75/.62/.35,8.35/.95/.46,8.95/.42/.3}{\path[fill=blue!60] (\x,-2.95) rectangle ++(.32,\h);\path[fill=orange!60] (\x,-2.95+\h) rectangle ++(.32,\v);}
\draw[teal!75!black,line width=1pt] (8.23,-3.03) rectangle (8.79,-1.46);

\node[font=\footnotesize] at (11.43,-1.77) {$i^*=\arg\max_{i\notin S}a_i(S)$};
\node[font=\footnotesize] at (11.43,-2.4) {$S\leftarrow S\cup\{i^*\}$};
\node[font=\footnotesize] at (10.34,-3.45) {$a_i(S)=(1-\lambda)b_i(S)+\lambda\hat d_i(S)$};
\foreach \y/\c in {-1.85/teal,-2.5/blue,-3.15/orange}{\pic at (.55,\y) {card=\c};\draw[black!55,line width=.9pt] (1.45,\y+.28)--(3.72,\y+.28);\draw[black!30] (1.45,\y+.1)--(3.15,\y+.1);\draw[teal!75!black,line width=1.2pt] (4.17,\y+.2)--(4.31,\y+.06)--(4.58,\y+.36);}
\node[font=\footnotesize] at (3.06,-3.65) {$|S|=K=\min(k,|V|)$};
\draw[flow,dashed] (10.34,4.05)--(10.34,3.4);
\draw[flow] (6.12,1.9)--(7.28,1.9);
\draw[flow] (10.34,.35)--(10.34,-.65);
\draw[flow] (7.28,-2.48)--(6.12,-2.48);
\node[font=\scriptsize,fill=white,align=center] at (6.7,-2.07) {cap\ reached};
\draw[flow] (13.4,-2.08)--(14.03,-2.08)--(14.03,1.9)--(13.4,1.9);
\node[font=\footnotesize,rotate=90,fill=white] at (14.03,-.12) {repeat while $|S|<K$};
\end{tikzpicture}}
\caption{SEF-DG selection loop. Historical incident labels train the gain model. At deployment, each review updates the observable selected set.}\label{fig:workflow}
\end{figure}

We present SEF-DG, which learns the additional incident-discovery value of each alert given the selected set and combines it with MMR to allocate a limited review budget.
SEF-DG combines additional-discovery prediction with cosine MMR. Figure~\ref{fig:workflow} separates historical supervision from the deployed selection loop. 

\subsection{Observable Selection State}
A boosted-tree model $m$ predicts
$\hat d_i(S)=m(z_i(S))\in[0,1]$,
an estimate of the probability that target~\eqref{eq:dgtarget} equals one. The state combines normalized alert features $x_i\in\mathbb{R}_{\ge0}^{d}$ with observable selection summaries. Denote $z_i(S)$ for the input to the fitted model. In the historical queue evaluation $z_i(S)=\phi_i(S)$, where
\begin{equation}
 \phi_i(S)=\big[x_i;\psi_i(S)\big],
 \qquad \psi_i(S)\in\mathbb{R}^{p},
 \label{eq:statefeatures}
\end{equation}
where $d$ is the alert-feature dimension, $p$ is the summary dimension, and the semicolon denotes concatenation. The summaries describe relevance, selected-alert similarities, metadata agreement, temporal gaps, selected-set size, score interactions and entity-set overlap. Appendix~\ref{app:features} specifies the transformations and empty-state defaults.
Selected grades and incident identities are excluded from the deployed state. After each choice, only metadata-based comparisons change. The model may discount redundant evidence, but its discovery predictions remain uncertain.

\noindent\textbf{Weak signals in the streaming evaluation.}
For the augmented model, set $z_i(S)=[\phi_i(S);w_i(t)]$ at review time $t$. The streaming baseline uses the same compact $\phi_i(S)$ as the augmented model. To form $w_i(t)$, append the entity's recent Frequency, background-normalized count (SNR) and rule Entropy to the gain-model state. These features belong to the candidate alert and summarize evidence available at ranking time. They can raise estimated discovery gain for a weak alert while the selected-set features still describe redundancy. The MMR reference and additional-incident training label stay fixed. Section~\ref{sec:streamgain} evaluates this extension on paired streams.

\subsection{Historical State Construction and Cross-Fitting}
Historical organizations are separated into fitting and tuning sets. Within each fitting queue, we generate selected-set prefixes using reference selectors and random subsets, deduplicate the sets and exclude already selected candidates. Each remaining candidate forms an action-training example
$(\phi_i(S),Z_i(S))$.
A fixed sampling procedure controls the number of training rows.
To construct relevance features for gain training, fitting organizations are partitioned into $F$ disjoint folds. Each fitting alert receives a score from a base model trained without its organization fold. Tuning and evaluation alerts receive scores from the base model fitted on all fitting organizations. Cross-fitting prevents direct same-organization score fitting for gain-training examples; it does not eliminate rollout distribution shift.
We consider gain models with uniform action weights or weights inversely proportional to the fitting organization's positive-incident count. These variants share the same sampled action rows. Their training hyperparameters are specified in the experimental protocol and remain fixed during evaluation. Organization weighting is a heuristic rather than an exact reduction from macro recall to prediction loss.
\subsection{MMR Mixture and Selection}
For relevance weight $\beta\in[0,1]$ and discovery weight $\lambda\in[0,1]$, define
\begin{align}
 b_i(S)
 &=\beta\hat r_i+(1-\beta)
 \left[1-\max_{h\in S}\operatorname{cos}(x_i,x_h)\right],
 \label{eq:reference}\\
 a_i(S)
 &=(1-\lambda)b_i(S)+\lambda\hat d_i(S).
 \label{eq:mixture}
\end{align}
The empty maximum is zero. Nonnegative unit-normalized features give
$0\le b_i(S)\le1$.
The ranking induced by $b_i(S)$ equals ordinary MMR because the added shift $1-\beta$ is common to all candidates. Here $\beta$ balances relevance and similarity within MMR, while $\lambda$ controls reliance on learned discovery.

\begin{algorithm}[t!]
\caption{SEF-DG: additional-discovery selection}\label{alg:dg}
\begin{algorithmic}[1]
\Require Queue $V$, cap $k$, fixed base scores $\hat r$, metadata $x$,
gain model $m$, parameters $\beta,\lambda$
\Ensure Review set $S$ with $|S|=\min(k,|V|)$
\State $S\gets\varnothing$
\If{the fitted model uses streaming evidence}
 \State Compute $w_i(t)$ for each entity represented in $V$ from counts through $t$
\EndIf
\While{$|S|<\min(k,|V|)$}
 \For{each $i\in V\setminus S$}
  \State Build $\phi_i(S)$ from candidate and selected-alert metadata
  \State Set $z_i(S)\gets\phi_i(S)$, appending $w_i(t)$ for the augmented model
  \State Predict $\hat d_i(S)\gets m(z_i(S))$
  \State Compute $b_i(S)$ and $a_i(S)$ using
         Eqs.~\eqref{eq:reference}--\eqref{eq:mixture}
 \EndFor
 \State $i^*\gets\arg\max_{i\in V\setminus S}a_i(S)$
        \Comment{fixed input-order ties}
 \State $S\gets S\cup\{i^*\}$
\EndWhile
\State \Return $S$
\end{algorithmic}
\end{algorithm}

In streaming replay, each minute starts a fresh queue and selected set. Rule counts are fixed during that minute, while selection summaries change after each choice. The paired streaming experiment fixes both mixture weights across the two fits. In the GUIDE evaluation, for each review cap, tuning selects a gain model and mixture weight from a finite policy bank $\mathcal P_k$. The bank includes $\lambda=0$ as the original-MMR fallback. Candidates are ranked by tuning macro incident recall, followed by repeated-incident recall, inherited-label precision and a fixed bank order. Selected configurations are recorded before evaluation outcomes are computed.
Fallback availability does not guarantee future noninferiority when tuning selects another policy. Likewise, $\lambda=1$ gives a fully learned selector rather than an incident oracle.

\subsection{Selection Replay and Computational Cost}
Queues are ordered by organization, released day, timestamp, and alert key.
The alert key resolves ties and identifies saved selections. Predictive
features exclude this key. Given the normalizer, fitted models, selected
parameters, and input order, the selection sequence can be replayed.
Saved selections allow independent reconstruction of incident discoveries
and review counts. Analyst adjudications and response times require
separate records.
For a queue of $n$ alerts with feature dimension $d$ and review cap $k$,
the implementation returns the full queue when $n\le k$. Otherwise, let
$T_m$ denote the cost of evaluating the gain model for one candidate.
Direct state recomputation takes $O(nk^2d+nkT_m)$ time plus the cost of
entity-set comparisons and uses $O(nd+nk)$ storage beyond the fitted
models and entity sets. Appendix~\ref{app:controls} defines the reference
selectors.
\section{Core Performance Analysis}\label{sec:theory}
In this section, we study how many distinct incidents a fixed review budget can uncover and how soon a weak signal can reach review. Theorem~\ref{thm:coverage} first identifies what the historical training label estimates at each selection step.

\begin{theorem}[Conditional incident coverage]\label{thm:coverage}
For fixed observable information $X$, the function $f$ in Eq.~\eqref{eq:conditional} is normalized, nonnegative, monotone and submodular. Its marginal satisfies
\begin{equation}
 d_i(S)=\mathbb E\big(Z_i(S)\mid X\big)\in[0,1].\label{eq:targetmarginal}
\end{equation}
For $A\subseteq B$ and $i\notin B$, $d_i(A)\ge d_i(B)$; no conditional independence of alerts or incident memberships is required.
\end{theorem}
\sectionproofref{app:proofcoverage}
Once an incident is represented, another alert from it adds no coverage. This explains why the learning target changes with the selected set.
Theorem~\ref{thm:gain} translates ranking-score error into a loss of incident coverage. Put $\alpha_k=1-(1-1/k)^k$, the finite-cap greedy factor, and let $S_V^*$ maximize $f$ on the fixed support $V$ under cap $k$.

\begin{theorem}[Marginal-error bound for direct-gain selection]\label{thm:gain}
Suppose every unselected candidate queried at each realized greedy state obeys $|a_i(S)-d_i(S)|\le\eta$, where $\eta\ge0$. Algorithm~\ref{alg:dg} returns $\widehat S$ satisfying
\begin{equation}
 f(\widehat S)\ge\alpha_k f(S_V^*)-2k\eta,\qquad \alpha_k\ge1-1/e.\label{eq:gainbound}
\end{equation}
For Eq.~\eqref{eq:mixture}, the sufficient assumption $|\hat d_i(S)-d_i(S)|\le\epsilon$ gives $\eta=\lambda\epsilon+(1-\lambda)$. If $|V|<k$, full selection is optimal on $V$.
\end{theorem}
\sectionproofref{app:proofgain}
At budget $k$, a uniform score error $\eta$ reduces the greedy coverage guarantee by at most $2k\eta$.
Theorem~\ref{thm:support} extends the comparison to omitted candidates and a changed evaluation objective. For the full queue $\Omega$, let $r_i=\mathbb E(Y_i\mid X)$ be the conditional probability of positive-incident membership. Define $\Gamma_k$ as the sum of the largest at most $k$ probabilities among omitted alerts $\Omega\setminus V$, or zero when none are omitted. Let $T(S)$ be another set utility satisfying $|T(S)-f(S)|\le\delta$ for every full-support set within cap, with $\delta\ge0$.

\begin{theorem}[Support and target mismatch]\label{thm:support}
Under Theorem~\ref{thm:gain}'s assumptions on fixed $V\subseteq\Omega$,
\begin{equation}
 T(\widehat S)\ge\alpha_k\max_{S\subseteq\Omega,\ |S|\le k}T(S)
 -\alpha_k\Gamma_k-2k\eta-(1+\alpha_k)\delta.\label{eq:supportbound}
\end{equation}
The comparison uses the same cap, without additional mandatory reservations.
\end{theorem}
\sectionproofref{app:proofsupport}
Reviewing the full curated candidate pool removes the omission penalty in GUIDE. A change in the evaluation objective can still incur the mismatch penalty. 

\subsection{Early review of dispersed weak signals}
We study when weak signals from multiple rules can bring an incident to review earlier under a fixed review budget.
Let $D$ be the number of minutes from onset to the first review that reveals the incident. A review at onset has delay zero. Set $D=\infty$ if the incident is never discovered.
\begin{lemma}[Capped delay and cumulative discovery]\label{lem:delay}
For an integer horizon $H\ge1$ and $F(t)=\Pr(D\le t)$,
\[
 \mathbb E(\min(D,H))=\sum_{t=0}^{H-1}(1-F(t)).
\]
Thus the mean capped lead of policy $A$ over $B$ equals $\sum_{t=0}^{H-1}(F_A(t)-F_B(t))$.
\end{lemma}
\sectionproofref{app:proofdelay}
Two policies can reach the same final recall while differing in mean delay. Earlier discoveries count in every subsequent minute up to the horizon.
Consider an additive score that sums background-adjusted evidence across $m$ rules for each entity. Theorem~\ref{thm:early} asks when small contributions across rules suffice to bring the affected entity into the review budget.
\begin{theorem}[Early review under dispersed rule evidence]\label{thm:early}
Rank $N\ge2$ entities by decreasing score and review the first $1\le B\le N$. For the affected entity $a$ and each other entity $i$, let $G_i$ be the score of $a$ minus that of $i$. Assume $\mathbb E(G_i)\ge m\mu$ and
\[
 \mathbb E\!\left(\exp\!\left\{-u\bigl(G_i-\mathbb E(G_i)\bigr)\right\}\right)\le \exp(u^2 m\sigma^2/2)
 \quad (u\ge0),
\]
where $m\ge 1$ is the number of rules, $\mu>0$ is a lower bound on the
expected score gap per rule, $\mathbb E(G_i)/m$, and $\sigma>0$ controls
downward fluctuations of the total score gap through the variance proxy
$m\sigma^2$. Under any tie rule, the probability of excluding $a$ is at most
\[
 q=\min\left\{1,\frac{N-1}{B}\exp\left(-\frac{m\mu^2}{2\sigma^2}\right)\right\}.
\]
If these assumptions hold conditionally on every pre-review history before discovery, with the same constants, and reviewing $a$ reveals the incident, then for $1\le k\le H$,
\[
 \Pr(D\ge k)\le q^k,\qquad
 \mathbb E(\min(D,H))\le\sum_{k=1}^{H}q^k.
\]
\end{theorem}
\sectionproofref{app:proofearly}
Combining rules tightens the miss bound when their mean evidence accumulates faster than its noise. Repeating a single noisy rule need not help.

\paragraph{From rule evidence to the deployed score.}
Corollary~\ref{cor:mixreview} gives a sufficient score gap for Algorithm~\ref{alg:dg} to select evidence of a specified incident at its next review.
\begin{corollary}[First review under the SEF-DG mixture]\label{cor:mixreview}
At a reached state $S$, partition the remaining candidates into a nonempty set $A$ whose review would reveal a specified, as yet undiscovered incident and its nonempty complement $C$. Define
\[
 \Delta_S=\max_{i\in A}d_i(S)-\max_{j\in C}d_j(S),\quad
 R_S=\max_{j\in C}b_j(S)-\min_{i\in A}b_i(S).
\]
Suppose $|m(z_i(S))-d_i(S)|\le\epsilon_S$ for every remaining candidate. If
\[
 \lambda(\Delta_S-2\epsilon_S)>(1-\lambda)R_S,
\]
the next alert chosen by Algorithm~\ref{alg:dg} belongs to $A$. If, conditional on each surviving pre-minute history, the probability of a nonempty review opportunity satisfying this condition at the first choice (or having only revealing candidates) is at least $p$, then $\Pr(D\ge k)\le(1-p)^k$ for $k$ available minutes from onset.
\end{corollary}
\sectionproofref{app:proofmixreview}
A revealing alert reaches review when its discovery advantage survives both prediction error and the MMR preference for competing alerts. The streaming experiment measures the resulting choices and delays; the error bound remains an assumption.

\section{Evaluation}\label{sec:experiments}
\subsection{Incident discovery on GUIDE}
We evaluate 217,189 alerts from 1,043 organizations held out from fitting and tuning. Daily review budgets are 5, 10 and 20 alerts. Incident recall counts distinct positive incidents reached across days and averages over eligible organizations. Repeated-incident recall restricts this calculation to incidents with multiple alerts. Appendix~\ref{sec:metrics} defines all four metrics and their denominators.
\begin{table}[!htb]\centering\small
\caption{Organization-macro outcomes. $R_k$: Incident Recall; $R^{\rm rep}_{10}$: Repeated-Incident Recall; $P_{10}$: Inherited-Label Precision; $\mathrm{Rep.}_{10}$: Repeated-Selection Fraction. Recall denominators 441/130; other columns 1,043. Bold numbers mark column optima using unrounded values (higher recall/precision, lower Rep.); the proposed method name is bold.}\label{tab:mainresults}
\begin{adjustbox}{max width=\linewidth}
\begin{tabular}{lrrrrrr}\toprule
Method & $R_5$ & $R_{10}$ & $R_{20}$ & $R^{\rm rep}_{10}$ & $P_{10}$ & Rep.$_{10}$\\\midrule
Score top-k & 0.7897 & 0.8713 & 0.9261 & 0.8554 & 0.1758 & 0.06468\\
MMR~\cite{carbonell1998mmr} & \textbf{0.8177} & 0.8854 & 0.9355 & 0.9216 & 0.1760 & 0.06399\\
Facility Location~\cite{lin2011submodular} & 0.7963 & 0.8741 & 0.9271 & 0.8714 & 0.1760 & 0.06396\\
DPP-MAP~\cite{chen2018dpp} & 0.8142 & 0.8810 & 0.9336 & 0.8986 & 0.1760 & 0.06403\\
Max-Sum~\cite{borodin2017maxsum} & 0.8059 & 0.8801 & 0.9355 & 0.8944 & 0.1758 & 0.06380\\
k-center greedy~\cite{gonzalez1985} & 0.8107 & 0.8829 & 0.9289 & \textbf{0.9404} & \textbf{0.1765} & 0.06364\\
\textbf{SEF-DG (ours)} & 0.8109 & \textbf{0.8872} & \textbf{0.9385} & 0.9245 & 0.1762 & \textbf{0.06356}\\
\bottomrule\end{tabular}
\end{adjustbox}

\end{table}
At the primary cap of ten, SEF-DG reached .8872 incident recall versus .8854 for MMR. The simultaneous 95\% interval for the paired difference was [$-.00339,.00703$] across a family of 30 contrasts. MMR performed better at five reviews, and k-center achieved the highest repeated-incident recall at ten. Holding the learned prediction at its empty-state value reduced recall to .8793 in a post-hoc control. Appendix Figure~\ref{fig:paired} gives the simultaneous intervals for each comparator.

\subsection{Controlled checks of the theory}
We check that across 100 finite synthetic queues, the expected historical gain target
matched the coverage marginal to numerical precision. Increasing the
injected marginal error from zero to .30 reduced mean utility from .9918
to .9260 of the optimum. Figure~\ref{fig:theory-validation} compares
achieved utility with the lower bounds from Theorems~\ref{thm:gain}
and~\ref{thm:support}. All 3,600 combinations of prediction error,
candidate omission and target mismatch satisfied the bounds to numerical
tolerance (Appendix~\ref{sec:theory-validation}).

Table~\ref{tab:earlybound} checks the exclusion and delay bounds of
Theorem~\ref{thm:early} using 100,000 streams per rule count with known
score distributions. With one review per minute, increasing the rule count
from four to sixteen reduced the first-review miss rate from .32624 to
.05972 and its upper bound from 1 to .4226. With sixteen rules and two
reviews per minute, mean capped delay was .0100 minutes against an upper
bound of .2678.

\begingroup
\setlength{\floatsep}{6pt plus 1pt minus 1pt}
\setlength{\textfloatsep}{8pt plus 1pt minus 2pt}
\setlength{\intextsep}{6pt plus 1pt minus 1pt}

\begin{figure}[!htb]
\centering
\includegraphics[width=\linewidth]{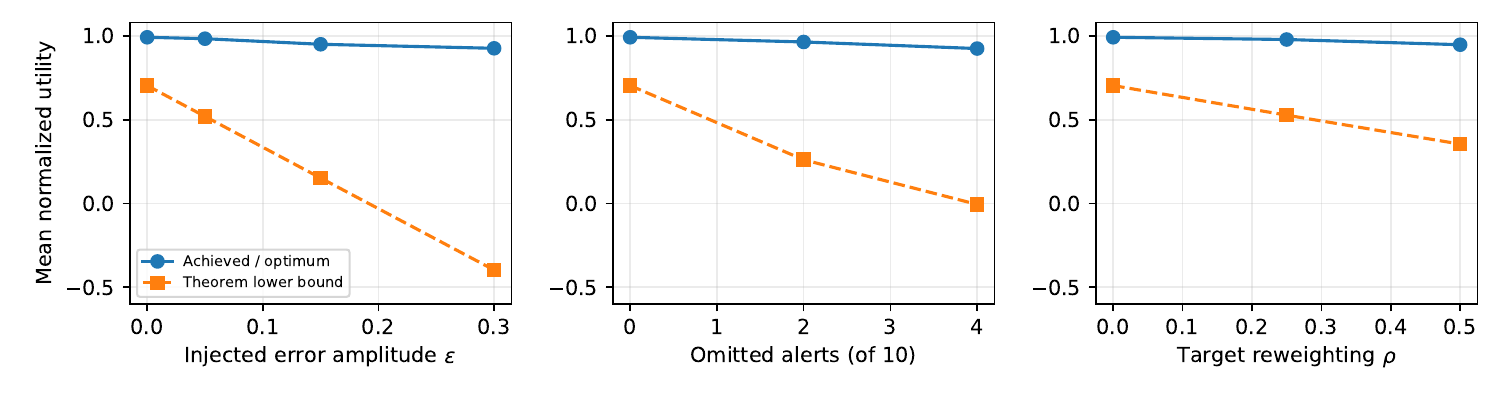}
\caption{Achieved utility and theoretical lower bounds as prediction
error (left), candidate omission (middle), or target mismatch (right)
varies. Each panel holds the other perturbations at zero. Values are
normalized per queue by the full-support $f$ optimum in the first two
panels and by the $T$ optimum in the last.}
\label{fig:theory-validation}
\end{figure}

\begin{table}[!htb]
\centering\small
\caption{Controlled check of Theorem~\ref{thm:early}. Miss 1 and Miss 3
give the fractions of streams in which the affected entity was excluded
on the first review and on all first three reviews, respectively. Delay
is measured in minutes from onset, with zero for immediate discovery and
a cap of five for a miss. The final column gives the delay bound
$\sum_{k=1}^{5}q^k$.}
\label{tab:earlybound}
\begin{tabular}{rr rrr rrr}\toprule
 & & \multicolumn{3}{c}{Observed} & \multicolumn{3}{c}{Theorem upper bound}\\
$m$ & $B$ & Miss 1 & Miss 3 & Delay & $q$ & $q^3$ & Delay\\\midrule
4 & 1 & 0.32624 & 0.03501 & 0.4838 & 1.0000 & 1.0000 & 5.0000 \\
4 & 2 & 0.12126 & 0.00180 & 0.1385 & 0.9189 & 0.7760 & 3.9078 \\
8 & 1 & 0.17774 & 0.00543 & 0.2155 & 1.0000 & 1.0000 & 5.0000 \\
8 & 2 & 0.04873 & 0.00014 & 0.0512 & 0.5630 & 0.1784 & 1.2153 \\
16 & 1 & 0.05972 & 0.00016 & 0.0636 & 0.4226 & 0.0755 & 0.7220 \\
16 & 2 & 0.00995 & 0.00000 & 0.0100 & 0.2113 & 0.0094 & 0.2678 \\
\bottomrule\end{tabular}

\end{table}

\FloatBarrier
\endgroup

\subsection{Do weak signals bring the first review forward?}\label{sec:streamgain}

\noindent\textbf{Feature contributions.}
In 500 paired single-incident streams, SNR provided the largest individual reduction in delay. SNR and Entropy together achieved the shortest mean capped delay (2.63 minutes), compared with 8.89 for severity alone and 2.99 for all three features. Below, the three bits indicate Frequency, SNR and Entropy, respectively. Found by 5 and 15 report the fractions discovered within those review opportunities. Lead is the mean time gained over severity alone.
\begin{center}\small
\begin{tabular}{lrrrr}\toprule
F/S/E bits & Found by 5 & Found by 15 & Delay (min) & Lead (min)\\\midrule
000 & 0.312 & 0.650 & 8.89 & 0.00 \\
001 & 0.444 & 0.836 & 6.60 & 2.29 \\
010 & 0.782 & 0.956 & 3.18 & 5.70 \\
011 & 0.834 & 0.982 & 2.63 & 6.26 \\
100 & 0.594 & 0.798 & 5.75 & 3.14 \\
101 & 0.610 & 0.870 & 5.12 & 3.77 \\
110 & 0.796 & 0.978 & 2.96 & 5.93 \\
111 & 0.780 & 0.984 & 2.99 & 5.90 \\

\bottomrule\end{tabular}\end{center}

\smallskip
\noindent\textbf{Effect on the learned selector.}
We trained two SEF-DG models on identical MMR prefixes from 300 streams,
varying only the inclusion of Frequency, SNR and Entropy. Both were
evaluated on the same 1,000 independent streams, each with three incidents,
twelve entities, four rules and two reviews per minute. The four additional
external selectors shared the same relevance scores and entity--rule
embedding. Their parameters were selected on 120 separate streams by
recall, with shorter delay breaking ties.

\par
\begingroup
\setlength{\intextsep}{5pt plus 1pt minus 1pt}
\begin{table}[H]
\centering\small
\caption{Paired streaming comparison. Recall counts distinct incidents.
Delay runs from onset to the first reviewed injected alert, with six
minutes assigned to a miss.}
\label{tab:streamgain}
\begin{tabularx}{\linewidth}{@{}>{\raggedright\arraybackslash}Xrr@{}}
\toprule
Selector & \shortstack[r]{Incident recall\\(\%)}
         & \shortstack[r]{Mean capped\\delay (min)} \\
\midrule
MMR~\cite{carbonell1998mmr}                & 95.47 & 1.449 \\
Facility Location~\cite{lin2011submodular} & 96.70 & 1.207 \\
DPP-MAP~\cite{chen2018dpp}                 & 95.03 & 1.497 \\
Max-Sum~\cite{borodin2017maxsum}           & 94.80 & 1.498 \\
Greedy $k$-center~\cite{gonzalez1985}      & 85.53 & 2.080 \\
SEF-DG (streaming state)                   & 95.23 & 1.461 \\
\textbf{SEF-DG + Frequency, SNR and Entropy}
  & \textbf{98.03} & \textbf{1.189} \\
\bottomrule
\end{tabularx}
\end{table}
\endgroup
\noindent
Adding the three features increased recall by 2.80 percentage points and
reduced mean capped delay by 0.272 minutes. The observed delay advantage
over Facility Location was 0.018 minutes. These estimates are conditional
on the fitted models and apply to synthetic streams with known onsets.
Appendix~\ref{app:streamgain} gives the experimental details.
\section{Conclusion and Limitations}
We studied additional-incident discovery under a fixed review cap and developed SEF-DG using observable selection state, cross-fitted relevance features and an MMR mixture. Three conditional results characterized coverage, marginal error and support/target mismatch. GUIDE experiments showed small primary-budget recall gains over MMR, but corrected intervals included zero, smaller-budget results favored MMR, and k-center achieved higher repeated-incident recall.
The guarantees concern conditional queue utility and do not certify fitted-model error or future noninferiority. Incomplete incident footprints, inherited grades, timestamp noise and shared-corpus evaluation limit generalization. Reused development data and post-hoc analyses warrant further independent validation.

\label{mainend}
\bibliographystyle{splncs04}
\bibliography{references}
\clearpage
\appendix
\renewcommand{\theHsection}{appendix.\Alph{section}}
\renewcommand{\theHsubsection}{\theHsection.\arabic{subsection}}
\setcounter{table}{0}\renewcommand{\thetable}{A\arabic{table}}
\renewcommand{\theHtable}{appendix.\arabic{table}}
\setcounter{figure}{0}\renewcommand{\thefigure}{A\arabic{figure}}
\renewcommand{\theHfigure}{appendix.\arabic{figure}}
\section{Proofs of the Main Results}\label{app:proofs}
This appendix contains complete proofs of the main-text results.

\subsection{Proof of Theorem~\ref{thm:coverage}}\label{app:proofcoverage}
Condition on $X$ and first fix one realization of incident assignments and their grades. For each positive incident $c$, let $W_c=\{i:c_i=c\}$ be its member alerts. Then
\[
 C(S)=\sum_{c:\,c\text{ positive}}\Ind\{S\cap W_c\ne\varnothing\}.
\]
Each term is zero at the empty set, is nonnegative, and cannot decrease when $S$ grows. Adding $i\notin S$ changes it only for $i$'s incident, and only when that incident is positive and unrepresented. Therefore
\[
 C(S\cup\{i\})-C(S)
 =\Ind\{Y_i=1,\ c_i\notin\{c_h:h\in S\}\}=Z_i(S).
\]
If $A\subseteq B$ and $i\notin B$, an incident unrepresented in $B$ is also unrepresented in $A$, hence $Z_i(A)\ge Z_i(B)$. Taking conditional expectations preserves this inequality, normalization, nonnegativity and monotonicity. Linearity gives $d_i(S)=\mathbb E(Z_i(S)\mid X)$; the indicator lies in $[0,1]$. Dependence between assignments and grades is unrestricted by this argument.
\qed

\subsection{Proof of Theorem~\ref{thm:gain}}\label{app:proofgain}
Let $S_t$ be the first $t$ choices and assume $|V|\ge k$. At a realized state, let $j$ maximize $d_j(S_t)$ among available alerts and $i$ maximize $a_i(S_t)$. The pointwise error assumption yields
\begin{align*}
 d_i(S_t)&\ge a_i(S_t)-\eta\\
 &\ge a_j(S_t)-\eta\\
 &\ge d_j(S_t)-2\eta.
\end{align*}
By monotonicity and diminishing returns,
\begin{align*}
 f(S_V^*)-f(S_t)
 &\le f(S_t\cup S_V^*)-f(S_t)\\
 &\le\sum_{j\in S_V^*\setminus S_t}d_j(S_t)
 \le k\max_{j\notin S_t}d_j(S_t).
\end{align*}
Define the optimality gap $G_t=f(S_V^*)-f(S_t)$. Combining the last two displays gives
\[
 G_{t+1}\le(1-1/k)G_t+2\eta.
\]
Since $f(\varnothing)=0$, repeated substitution implies
\begin{align*}
 G_k&\le(1-1/k)^k f(S_V^*)+2\eta\sum_{t=0}^{k-1}(1-1/k)^t\\
 &\le(1-1/k)^k f(S_V^*)+2k\eta.
\end{align*}
Rearranging proves Eq.~\eqref{eq:gainbound}; $(1-1/k)^k\le e^{-1}$ gives the classical factor. If $|V|<k$, monotonicity makes full selection optimal and the stated lower bound remains valid.
For the mixture, $b_i(S),d_i(S)\in[0,1]$. Thus
\begin{align*}
 |a_i(S)-d_i(S)|
 &\le\lambda|\hat d_i(S)-d_i(S)|+(1-\lambda)|b_i(S)-d_i(S)|\\
 &\le\lambda\epsilon+(1-\lambda).
\end{align*}
The first inequality is the triangle inequality applied to Eq.~\eqref{eq:mixture}. No calibration or baseline comparison is supplied by it. The required error control ranges over all available actions at the realized states; a small mean test loss does not imply that control.
\qed

\subsection{Proof of Theorem~\ref{thm:support}}\label{app:proofsupport}
From the action target, $Z_i(S)\le Y_i$, so $d_i(S)\le r_i$ for all admissible sets. For any full-support set $A$ with $|A|\le k$, remove its omitted alerts one at a time. Telescoping their conditional coverage marginals gives
\[
 f(A)-f(A\cap V)\le\sum_{i\in A\setminus V}r_i\le\Gamma_k.
\]
Let $S_T^*$ maximize $T$ on $\Omega$ under the same cap and let $S_V^*$ maximize $f$ on $V$. Since $S_T^*\cap V$ is feasible on $V$,
\[
 f(S_V^*)\ge f(S_T^*\cap V)\ge f(S_T^*)-\Gamma_k
 \ge T(S_T^*)-\delta-\Gamma_k.
\]
Apply Theorem~\ref{thm:gain} and the uniform target mismatch once more:
\begin{align*}
 T(\widehat S)&\ge f(\widehat S)-\delta\\
 &\ge\alpha_k f(S_V^*)-2k\eta-\delta\\
 &\ge\alpha_k T(S_T^*)-\alpha_k\Gamma_k-2k\eta-(1+\alpha_k)\delta.
\end{align*}
This proves the claim. Support and its observable construction may depend on $X$, but are fixed in this comparison. The cap is shared and no mandatory set is added. In the experiment, full support is only full relative to the curated retained queue; the proof cannot bound unknown evidence removed before that universe is defined.
\qed

\subsection{Proof of Lemma~\ref{lem:delay}}\label{app:proofdelay}
\begin{proof}
On each realization, $\min(D,H)=\sum_{t=0}^{H-1}\Ind\{D>t\}$, including when $D=\infty$. Taking expectations yields the identity. Subtracting the mean delay of $A$ from that of $B$ gives the lead formula.\qed
\end{proof}
\subsection{Proof of Theorem~\ref{thm:early}}\label{app:proofearly}
\begin{proof}
For $u>0$, exponential Markov gives
\[
 \Pr(G_i\le0)\le \mathbb E(e^{-uG_i})
 \le \exp(-um\mu+u^2m\sigma^2/2).
\]
Set $u=\mu/\sigma^2$. If $a$ is excluded, at least $B$ competitors attain a score at least as large as its score. With $C=\sum_{i\ne a}\Ind\{G_i\le0\}$, Markov's inequality yields
\[
 \Pr(a\text{ excluded})\le \Pr(C\ge B)
 \le B^{-1}\sum_{i\ne a}\Pr(G_i\le0)\le (N-1)e^{-m\mu^2/(2\sigma^2)}/B.
\]
Truncation at one yields $q$. No independence between competitors was used. Conditional on any surviving history, the same argument bounds the probability of one more miss by $q$, since review reveals the incident. Averaging over those histories gives $\Pr(D\ge j+1)\le q\Pr(D\ge j)$ for $j\ge0$. Iterating from $\Pr(D\ge0)=1$ and applying Lemma~\ref{lem:delay} proves both timing bounds.\qed
\end{proof}

\subsection{Proof of Corollary~\ref{cor:mixreview}}\label{app:proofmixreview}
\begin{proof}
Choose $i^*\in\arg\max_{i\in A}d_i(S)$. For any $j\in C$, uniform error implies $m(z_{i^*}(S))-m(z_j(S))\ge\Delta_S-2\epsilon_S$. Also $b_{i^*}(S)-b_j(S)\ge-R_S$. Substitution into Eq.~\eqref{eq:mixture} gives
\[
 a_{i^*}(S)-a_j(S)\ge\lambda(\Delta_S-2\epsilon_S)-(1-\lambda)R_S>0 .
\]
Every maximizer therefore belongs to $A$. Under the conditional opportunity assumption, survival for one more minute has probability at most $1-p$ on every surviving history. Iteration from onset gives the asserted tail bound. Later choices in the same minute can only add opportunities.\qed
\end{proof}

\section{Expanded Positioning and Reference Selectors}\label{app:position}
Table~\ref{tab:position} expands the design comparison. It compares information and objectives rather than claiming numerical superiority over systems requiring different telemetry.
\begin{table}[htbp]\centering\small
\caption{Expanded positioning by required information and objective. This is a design-scope comparison, not a numerical leaderboard. Provenance-based systems are not reproduced from GUIDE metadata.}\label{tab:position}
\begin{tabularx}{\linewidth}{>{\raggedright\arraybackslash}p{2.45cm}XX}\toprule
Approach & Information / objective & Relation to current study\\\midrule
NoDoze~\cite{Hassan2019NoDoze} & Provenance context for threat-alert triage & Related triage objective; richer dependencies\\
DeepCASE\newline\cite{deepcase} & Security-event context and analyst feedback & Learned context; our deployed loop has no label feedback\\
SLEUTH / HOLMES\newline\cite{sleuth,holmes} & Audit dependencies and attack reconstruction & Different input graphs and investigation outputs\\
KAIROS / FLASH / MAGIC\newline\cite{kairos,flash,magic} & Learned provenance representations for detection & Different telemetry and model complexity\\
NODLINK / ORTHRUS / TAPAS\newline\cite{nodlink,orthrus,tapas} & Fine-grained investigation, attribution, efficiency & Relevant operational goals; not executed controls here\\
GBDT ranking~\cite{friedman2001} & Historical grades and alert metadata & Executed static-score reference under the same cap\\
MMR~\cite{carbonell1998mmr} & Relevance and selected-alert similarity & Original executed external reference\\
Facility Location / DPP / Max-Sum / k-center~\cite{lin2011submodular,chen2018dpp,borodin2017maxsum,gonzalez1985} & Coverage, determinant, pair distance or radius & Supplemental executed alert-feature adapters\\
SEF-PC / RPC & Fixed proxy groups or historical alert relations & Frozen internal controls; no incident-recovery guarantee\\
SEF-DG & Historical new-incident targets and observable state & Direct discovery prediction, fixed MMR mixture, conditional error analysis\\\bottomrule
\end{tabularx}
\end{table}

\subsection{Executed Reference Allocators}\label{app:controls}
All controls operate on the same curated organization/day queue and cap. Score top-$k$ chooses the largest unchanged base scores. Original MMR chooses the largest $\beta\hat r_i-(1-\beta)\max_{h\in S}\operatorname{cos}(x_i,x_h)$, with its previously selected beta/kernel held fixed. Equation~\eqref{eq:reference} adds a common shift and gives the same order.

SEF-PC allocation uses primary-entity/six-hour groups. For group label $g(i)$, initialize survival $u_g=1$ and repeatedly choose the largest $\hat r_i u_{g(i)}$, updating $u_{g(i)}\leftarrow u_{g(i)}(1-\hat r_i)$. The current GUIDE control has full support, no critical reservation or outside inspection, $\theta=1$ and no stopping penalty. This is a frozen surrogate allocator, not a claim that the groups are ground-truth incidents. We do not retain the earlier screened-pipeline algorithm or its unrelated synthetic validations in this compact paper.
SEF-RPC was historically chosen from a learned-relation bank. Candidate pair edges join 16 nearest cosine neighbors and the next eight same-entity temporal neighbors, symmetrized. A fitting-only boosted-tree pair model uses agreement, time gaps, entity-set overlap, cosine and score summaries. Incident IDs supply historical pair labels only. At cap five the selected policy is the original six-hour control. At cap ten it uses soft coverage with relation cutoff .5 and mixture .75; target weights are inverse retained relation degree and greedy scores are its weighted noisy-OR marginals. At cap twenty it uses a score-ordered star partition with relation threshold .75 and $\theta=.5$. These previously frozen controls are not retuned on current organizations. Full configurations and exact code remain in the package; their extra optimization theorems are unnecessary for the direct-gain results and are omitted.
Gain-score MMR predicts from the gain model at empty state and uses that static value as MMR relevance. Historical selection chooses inverse-weighted training and $\beta=.5$ at cap five, uniform training and $\beta=1$ at cap ten, and uniform training and $\beta=.75$ at cap twenty. DG no-state is different: it retains the exact chosen SEF-DG model and mixture, while evaluating its learned component at empty state throughout the queue. Its reference MMR component still updates cosine redundancy. This matched ablation was added after seeing confirmation outcomes and has no separate corrected significance claim.

\section{Data, Features and Historical Selection}\label{app:features}
\begin{table}[!htb]\centering\small
\caption{Data used to develop and assess SEF-DG. Counts follow the same unambiguous-alert curation. Earlier test/confirmation organizations are excluded from direct-gain development. The repeated endpoint counts positive incidents with at least two distinct retained alerts.}\label{tab:cohorts}
\begin{tabular}{lrrrr}\toprule
Role & Organizations & Alerts & Positive incidents & Repeated\\\midrule
Fitting & 209 & 43,180 & 1,610 & 182\\
Tuning & 68 & 5,310 & 571 & 13\\
Earlier test & 77 & 25,643 & 1,826 & 77\\
Earlier RPC & 1,026 & 208,428 & 40,201 & 3,471\\
Current DG & 1,043 & 217,189 & 32,398 & 1,649\\\bottomrule
\end{tabular}
\end{table}
\subsection{Acquisition and Curation}
The official Microsoft GUIDE version-2 archive is pinned in the acquisition scripts. Both original evidence CSVs are scanned: 9,516,837 training rows and 4,147,992 test rows. The released queue-ranking file is unused. The observed archive is 538,287,656 bytes; the complete URL, SHA256, source metadata and CDLA-Permissive-2.0 license are retained with the data. The raw archive is omitted from delivery and can be reacquired and checksum-verified.
Within each selected organization, evidence is collapsed by alert key. A key with multiple incident IDs is dropped rather than duplicated into incident-labeled pseudo-alerts. Incidents without one retained adjudicated grade are excluded; detector/title/category conflicts are omitted. Released minimum timestamps and observed evidence/entity sets are retained. The current selected organization sample has zero conflicting-grade incidents and zero conflicting-metadata alert keys; the principal exclusions are the multi-incident and ungraded counts reported in the main text. Curation leaves incomplete incident footprints, so ``repeated'' refers to distinct retained alerts only.

\subsection{Base Features and State Transformations}
The 128-dimensional nonnegative feature hasher receives detector/title/category indicators, evidence-type presence and the log of one plus the number of evidence types. It never receives incident/organization/alert IDs, actions, verdicts or grade. The base HGB uses 80 iterations, 15 leaves, minimum leaf size 15, $L_2=1$, seed zero and no early stopping. Four cross-fitted models use identical hyperparameters and original fitting organizations only. 
Fitting-only missing sentinels are device 98799, account 425863 and IP 360606, obtained by the original high-frequency-value rule. Remove these values before set comparisons. A primary entity is the smallest remaining device, otherwise account, otherwise IP; if all are absent, use a unique alert singleton. Equality is used within an organization/day, not as a learned numerical identity. Cosines use row-normalized hashed vectors. Jaccard similarity is intersection size divided by union size, with empty-union similarity zero.
\begin{table}[htbp]\centering\small
\caption{The 18 state summaries appended to normalized alert features. $q_i=\hat r_i$ in this table; $t_i$ is within-day time in minutes; $s=|S|$. For each log-transformed feature with value $x$, we use the natural logarithm $\log(1+x)$. All comparisons use observed metadata.}\label{tab:features}
\begin{tabularx}{\linewidth}{lX}\toprule
Summary & Exact transformation / empty-state default\\\midrule
Base score & $q_i$\\
Maximum / mean cosine & $\max_{h\in S}\operatorname{cos}(x_i,x_h)$ and mean; both zero if empty\\
Score-weighted cosine & $\max_{h\in S}q_h\operatorname{cos}(x_i,x_h)$; zero if empty\\
Four agreement counts & Log counts sharing primary entity, detector, title, category\\
Nearest time & Log minimum $|t_i-t_h|$; default log$(1+1440)$\\
Same-entity nearest time & Log minimum shared-entity gap; default log$(1+1440)$\\
Selected count & $s/20$\\
Two score interactions & $q_i$ times maximum cosine; $q_i$ times one minus that cosine\\
Maximum selected score & $\max_{h\in S}q_h$; zero if empty\\
Four set similarities & Maximum Jaccard for type/device/account/IP sets; zero if empty\\\bottomrule
\end{tabularx}
\end{table}
The sampler generates MMR and score prefixes and two clipped random subsets per fitting queue, deduplicates selected sets, excludes selected candidates and samples action rows uniformly using seed 1700. Uniform and inverse-positive-incident variants share exactly those rows. For the latter, row weight is $1/\max(1,N_o)$, with $N_o$ the original fitting organization's positive-incident count; weights are rescaled to sample mean one. The original fitting data contain 1,610 positive incidents, but repeated and easy states may still dominate action-row counts. No empirical loss is equated with the uniform error assumption in Theorem~\ref{thm:gain}.

\subsection{Complete Development Bank}
Policy selection uses the original tuning organizations only. The primary mixture .25 improves tuning incident recall by .00017 over the MMR fallback. Only 29 tuning organizations have positive incidents and eight have repeated incidents, so a small difference can be unstable. The full candidate table is retained instead of selecting a favorable subset.
\begin{longtable}{llrrrr}
\caption{Complete direct-gain historical bank. U: uniform training; I: inverse-positive-incident weighting. R5/R10/R20 and Rep10 are tuning scores, not confirmation estimates. DG retains original cap-specific MMR weights .25/.5/.25.}\label{tab:dgbank17}\\
\toprule Method & Configuration & R5 & R10 & R20 & Rep10\\\midrule\endfirsthead
\toprule Method & Configuration & R5 & R10 & R20 & Rep10\\\midrule\endhead
\bottomrule\endfoot
DG & U, $\lambda=0.25$ & 0.792 & 0.910 & 0.994 & 0.917\\
DG & U, $\lambda=0.5$ & 0.789 & 0.904 & 0.994 & 0.958\\
DG & U, $\lambda=0.75$ & 0.797 & 0.906 & 0.994 & 1.000\\
DG & U, $\lambda=1.0$ & 0.777 & 0.903 & 0.983 & 1.000\\
DG & I, $\lambda=0.25$ & 0.792 & 0.909 & 0.993 & 0.917\\
DG & I, $\lambda=0.5$ & 0.784 & 0.897 & 0.994 & 0.917\\
DG & I, $\lambda=0.75$ & 0.791 & 0.884 & 0.988 & 0.917\\
DG & I, $\lambda=1.0$ & 0.763 & 0.889 & 0.986 & 0.917\\
DG & U, $\lambda=0.0$ & 0.787 & 0.910 & 0.991 & 0.917\\
Score-MMR & U, $\beta=0.25$ & 0.791 & 0.889 & 0.991 & 0.917\\
Score-MMR & U, $\beta=0.5$ & 0.785 & 0.898 & 0.994 & 0.917\\
Score-MMR & U, $\beta=0.75$ & 0.773 & 0.913 & 0.994 & 0.917\\
Score-MMR & U, $\beta=1.0$ & 0.772 & 0.914 & 0.991 & 0.917\\
Score-MMR & I, $\beta=0.25$ & 0.787 & 0.889 & 0.968 & 0.958\\
Score-MMR & I, $\beta=0.5$ & 0.795 & 0.890 & 0.965 & 0.917\\
Score-MMR & I, $\beta=0.75$ & 0.787 & 0.884 & 0.966 & 0.917\\
Score-MMR & I, $\beta=1.0$ & 0.762 & 0.869 & 0.946 & 0.917\\
\end{longtable}

\section{Earlier Comparisons and Complete Current Outcomes}\label{app:history}
The direct-gain research direction follows two earlier production comparisons. On the original 77 test organizations, PC/MMR cap-ten recall was .8369/.8417 and repeated recall .6423/.7662. The paired PC-minus-MMR simultaneous intervals were [-.0112,.0016] and [-.4558,.2080], with only 29 positive and ten repeated-positive organizations. The point estimates favored MMR without a corrected directional difference.
The subsequent relational confirmation retained 208,428 alerts from 1,026 different organizations. At cap ten, RPC/MMR incident recall was .8513/.8782 and repeated recall .8381/.9110. Its six corrected intervals all favored original MMR. This failed improvement is not removed from the development account or combined with the current sample. It motivated a changed learning target; its organizations do not train or select SEF-DG. 

\begin{table}[htbp]\centering\small
\caption{Earlier relational confirmation: RPC minus original MMR, retained as unsuccessful development context. All six intervals are below zero under its organization-paired Student model and six-comparison correction.}\label{tab:earlier}
\begin{adjustbox}{max width=\linewidth}
\begin{tabular}{llrrr}\toprule
Cap & Endpoint & Orgs & RPC minus MMR & Simultaneous 95\% CI\\\midrule
5 & Incident recall & 428 & -0.0320 & [-0.0529, -0.0111]\\
5 & Repeated recall & 144 & -0.0899 & [-0.1578, -0.0219]\\
10 & Incident recall & 428 & -0.0269 & [-0.0429, -0.0108]\\
10 & Repeated recall & 144 & -0.0729 & [-0.1222, -0.0235]\\
20 & Incident recall & 428 & -0.0182 & [-0.0311, -0.0053]\\
20 & Repeated recall & 144 & -0.0682 & [-0.1211, -0.0152]\\
\bottomrule\end{tabular}
\end{adjustbox}

\end{table}

\begin{longtable}{llrrrr}
\caption{Complete current means, including all added external selectors and original internal controls. R: incident recall; RepR: repeated recall; P: inherited-label precision; Extra: retrospective repeated-selection fraction. DG no-state is post-hoc; added external selectors are supplemental.}\label{tab:allmetrics}\\
\toprule Method & Cap & R & RepR & P & Extra\\\midrule\endfirsthead
\toprule Method & Cap & R & RepR & P & Extra\\\midrule\endhead
\bottomrule\endfoot
Score top-k & 5 & 0.7897 & 0.7937 & 0.1759 & 0.0578\\
Score top-k & 10 & 0.8713 & 0.8554 & 0.1758 & 0.0647\\
Score top-k & 20 & 0.9261 & 0.9248 & 0.1766 & 0.0691\\
MMR~\cite{carbonell1998mmr} & 5 & 0.8177 & 0.8973 & 0.1770 & 0.0566\\
MMR~\cite{carbonell1998mmr} & 10 & 0.8854 & 0.9216 & 0.1760 & 0.0640\\
MMR~\cite{carbonell1998mmr} & 20 & 0.9355 & 0.9618 & 0.1765 & 0.0687\\
Facility Location~\cite{lin2011submodular} & 5 & 0.7963 & 0.8245 & 0.1763 & 0.0566\\
Facility Location~\cite{lin2011submodular} & 10 & 0.8741 & 0.8714 & 0.1760 & 0.0640\\
Facility Location~\cite{lin2011submodular} & 20 & 0.9271 & 0.9194 & 0.1766 & 0.0688\\
DPP-MAP~\cite{chen2018dpp} & 5 & 0.8142 & 0.8815 & 0.1769 & 0.0567\\
DPP-MAP~\cite{chen2018dpp} & 10 & 0.8810 & 0.8986 & 0.1760 & 0.0640\\
DPP-MAP~\cite{chen2018dpp} & 20 & 0.9336 & 0.9619 & 0.1764 & 0.0684\\
Max-Sum~\cite{borodin2017maxsum} & 5 & 0.8059 & 0.8359 & 0.1763 & 0.0569\\
Max-Sum~\cite{borodin2017maxsum} & 10 & 0.8801 & 0.8944 & 0.1758 & 0.0638\\
Max-Sum~\cite{borodin2017maxsum} & 20 & 0.9355 & 0.9497 & 0.1763 & 0.0683\\
k-center greedy~\cite{gonzalez1985} & 5 & 0.8107 & 0.8940 & 0.1768 & 0.0568\\
k-center greedy~\cite{gonzalez1985} & 10 & 0.8829 & 0.9404 & 0.1765 & 0.0636\\
k-center greedy~\cite{gonzalez1985} & 20 & 0.9289 & 0.9605 & 0.1766 & 0.0687\\
SEF-PC allocation & 5 & 0.7956 & 0.8117 & 0.1762 & 0.0569\\
SEF-PC allocation & 10 & 0.8745 & 0.8728 & 0.1759 & 0.0639\\
SEF-PC allocation & 20 & 0.9295 & 0.9321 & 0.1766 & 0.0686\\
SEF-RPC & 5 & 0.7956 & 0.8117 & 0.1762 & 0.0569\\
SEF-RPC & 10 & 0.8720 & 0.8783 & 0.1756 & 0.0642\\
SEF-RPC & 20 & 0.9268 & 0.9251 & 0.1766 & 0.0691\\
MMR gain-score & 5 & 0.8153 & 0.8950 & 0.1778 & 0.0575\\
MMR gain-score & 10 & 0.8702 & 0.8458 & 0.1762 & 0.0648\\
MMR gain-score & 20 & 0.9313 & 0.9431 & 0.1769 & 0.0689\\
DG no-state & 5 & 0.7989 & 0.8305 & 0.1766 & 0.0578\\
DG no-state & 10 & 0.8793 & 0.8999 & 0.1759 & 0.0639\\
DG no-state & 20 & 0.9304 & 0.9254 & 0.1770 & 0.0689\\
SEF-DG & 5 & 0.8109 & 0.8804 & 0.1772 & 0.0569\\
SEF-DG & 10 & 0.8872 & 0.9245 & 0.1762 & 0.0636\\
SEF-DG & 20 & 0.9385 & 0.9627 & 0.1767 & 0.0686\\
\end{longtable}

The complete current outcomes include the cap-five loss, all reference methods, both positive and negative point differences and the separately identified post-hoc ablation. Precision inherits incident grades. Repetition is computed retrospectively over the full released period and is not a measured investigation-time reduction. The original six-contrast record remains available, while the expanded external comparison reports a 30-contrast family. No supplemental outcome changes any model or frozen setting.

\section{Supplemental External-Selector Comparison}\label{app:external20}
The original external baseline was principally MMR; PC/RPC and gain-score MMR were internal adaptations. This extension executes four additional published selector families on the same 1,043-organization cohort. Because that cohort was already inspected, it is an exploratory comparator expansion, not new independent confirmation. The original base and SEF-DG models, feature normalizer, selected parameters and outcome records are unchanged. Only original tuning organizations choose the added parameters. Every added method selects exactly $\min(k,n)$ alerts without test incident IDs or grade inputs.
Let $q_i=\hat r_i$, $C_{ij}=x_i^\top x_j$ and $D_{ij}=\|x_i-x_j\|_2/\sqrt2$ on the same nonnegative normalized metadata vectors. The following are explicit alert-task adapters; original application-specific representations are not retrained.

\subsection{Four Published Selection Families}
Facility Location~\cite{lin2011submodular} greedily maximizes
\[
 F(S)=b\sum_{i\in S}q_i+\frac{1-b}{n}\sum_{j\in V}\max_{i\in S}C_{ji}.
\]
The empty maximum is zero. Lazy marginal reevaluation gives the same greedy rule; comparisons use 12-decimal gain ties and then input order. The relevance coefficient $b\in\{.25,.5,.75,1\}$ is chosen on old tuning data. This is the standard facility-coverage objective plus modular alert relevance, not the full summarization system from the cited paper.
The DPP-MAP adapter~\cite{chen2018dpp} uses incremental Cholesky updates for fixed-size selection. Define $v_i=\exp(\gamma(q_i-\max_jq_j))$ and
\[
 L=\operatorname{diag}(v)(XX^\top+10^{-6}I)\operatorname{diag}(v).
\]
Rows of $X$ are the vectors $x_i$ here. The common quality scaling does not alter fixed-cardinality set ranking. Choose the largest Schur-complement residual and update the Cholesky factors to exactly $\min(k,n)$ choices. The ridge makes duplicate feature rows nonsingular; unlike unconstrained MAP, the rule does not stop early. Tune $\gamma\in\{.5,2,8,32\}$. This is a specified relevance/kernel adapter to the cited fast greedy method, not exact global MAP.
Max-Sum~\cite{borodin2017maxsum} applies the half-quality cardinality greedy rule, choosing the largest
\[
 \tfrac12 q_i+\frac{w}{\max(1,k-1)}\sum_{h\in S}D_{ih},
 \qquad w\in\{0,.25,1,4\}.
\]
The quality function is modular; the normalized Euclidean distance is metric. Scaling by the cap controls the pair-sum magnitude across budgets. This follows the cited greedy principle with our fixed alert score and metric, without a new incident-detection guarantee.
K-center greedy~\cite{gonzalez1985} starts at the highest base-score candidate and repeatedly selects the alert farthest from its closest selected center under Euclidean distance. This is a deterministic score-seeded instance of farthest-first selection; it has no tuned parameter. The score seed specifies the otherwise arbitrary first center. It does not perform active-learning label queries or retrain a neural representation.

\subsection{Tuning, Outcomes and Uncertainty}
The three parameterized methods each have four configurations per cap; k-center has one. The same old-tuning macro incident recall, repeated recall, precision and bank-order tie rule chooses them. Selected Facility Location weights are .25 at all caps; DPP coefficients are .5/32/2; Max-Sum weights are .25/.25/1 at caps5/10/20. Original MMR and SEF-DG settings are preserved. The search banks differ from DG's nine-policy bank and original MMR's earlier eight configurations, which limits claims of perfectly equal tuning opportunity.


\begin{longtable}{llrr}
\caption{All expanded DG-minus-reference contrasts. Each entry is difference [simultaneous95\% CI]. Thirty contrasts form one Bonferroni family. The expanded comparator study is retrospective.}\label{tab:expandedpaired}\\
\toprule Reference & Cap & Incident recall & Repeated recall\\\midrule\endfirsthead
\toprule Reference & Cap & Incident recall & Repeated recall\\\midrule\endhead
\bottomrule\endfoot
MMR & 5 & -0.0067 [-0.0225, 0.0090] & -0.0168 [-0.0722, 0.0385]\\
MMR & 10 & +0.0018 [-0.0034, 0.0070] & +0.0029 [-0.0135, 0.0193]\\
MMR & 20 & +0.0031 [-0.0070, 0.0131] & +0.0008 [-0.0086, 0.0103]\\
Facility Location & 5 & +0.0146 [-0.0013, 0.0306] & +0.0559 [-0.0125, 0.1243]\\
Facility Location & 10 & +0.0131 [-0.0009, 0.0270] & +0.0532 [-0.0086, 0.1149]\\
Facility Location & 20 & +0.0114 [0.0001, 0.0227] & +0.0432 [-0.0154, 0.1019]\\
DPP-MAP & 5 & -0.0033 [-0.0175, 0.0109] & -0.0010 [-0.0441, 0.0420]\\
DPP-MAP & 10 & +0.0062 [-0.0048, 0.0172] & +0.0260 [-0.0214, 0.0733]\\
DPP-MAP & 20 & +0.0049 [-0.0026, 0.0124] & +0.0008 [-0.0086, 0.0103]\\
Max-Sum & 5 & +0.0050 [-0.0127, 0.0227] & +0.0446 [-0.0204, 0.1096]\\
Max-Sum & 10 & +0.0071 [-0.0053, 0.0195] & +0.0301 [-0.0184, 0.0786]\\
Max-Sum & 20 & +0.0030 [-0.0039, 0.0099] & +0.0130 [-0.0154, 0.0414]\\
k-center greedy & 5 & +0.0002 [-0.0132, 0.0137] & -0.0136 [-0.0684, 0.0412]\\
k-center greedy & 10 & +0.0042 [-0.0081, 0.0166] & -0.0159 [-0.0544, 0.0226]\\
k-center greedy & 20 & +0.0097 [-0.0051, 0.0244] & +0.0021 [-0.0078, 0.0120]\\
\end{longtable}

The expanded family contains 30 DG-minus-reference contrasts: five external references, three caps, two recall endpoints. Bonferroni organization-paired Student intervals use the same 441/130 organization denominators as the original outcomes. All ten primary-cap intervals contain zero. The sole strictly positive lower endpoint is incident recall versus Facility Location at cap20; its lower bound is close to zero. K-center instead has the higher primary repeated-recall point estimate. None of these surrogate selection principles implies true-incident dominance.
Independent validation recomputes all 12,516 new organization/method/cap outcomes from selected IDs, checks every daily count against original methods, reproduces all 30 intervals, and verifies old-tuning argmax choices and frozen code/configuration hashes. Implementations are checked on 520 randomized dense-objective greedy comparisons and on collinear-feature/exact-count cases. These are implementation checks, not detection-performance guarantees. The added run took 101.6 seconds for the twelve method/cap evaluations and preparation in the recorded single-thread environment, excluding tuning.

\section{Evaluation Definitions and Extended Results}\label{app:evalextended}
\subsection{Evaluation Metrics}\label{sec:metrics}
For cap $k$, let $S_{o,k}$ be the union of daily selections for organization $o$, $\mathcal I_o^+$ its retained positive incidents, and $\mathcal I_o^{+,\rm rep}$ the positive incidents with at least two distinct retained alerts. We report four organization-macro metrics: (i) \textbf{Incident Recall} ($R_k$), (ii) \textbf{Repeated-Incident Recall} ($R_k^{\rm rep}$), (iii) \textbf{Inherited-Label Precision} ($P_k$), and (iv) \textbf{Repeated-Selection Fraction} ($\mathrm{Rep.}_k$). Their organization-level scores are
\begin{align}
 R_{o,k}
 &=\frac{|\{c_i:i\in S_{o,k},\ Y_i=1\}|}{|\mathcal I_o^+|},
 \label{eq:recall}\\
 R_{o,k}^{\rm rep}
 &=\frac{|\{c_i:i\in S_{o,k},\ Y_i=1\}\cap\mathcal I_o^{+,\rm rep}|}
 {|\mathcal I_o^{+,\rm rep}|},
 \label{eq:repeatedrecall}\\
 P_{o,k}&=\frac{\sum_{i\in S_{o,k}}Y_i}{|S_{o,k}|},
 \label{eq:precision}\\
 \mathrm{Rep.}_{o,k}&=1-\frac{|\{c_i:i\in S_{o,k}\}|}{|S_{o,k}|}.
 \label{eq:precision_repetition}
\end{align}
The reported $R_k$, $R_k^{\rm rep}$, $P_k$ and $\mathrm{Rep.}_k$ are the respective organization means. Recall averages omit empty positive-incident denominators; precision and repetition omit empty selected sets. Incident Recall is primary. Precision inherits incident grades; repetition counts all grades and is lower when fewer selections repeat an incident, without implying that repeated evidence lacks investigative value. Metrics aggregate over the released period, while selection state resets daily, so they differ in scope from conditional queue utility.

\subsection{Extended protocol and comparisons}
First, we consider that GUIDE version 2~\cite{freitas2025guide} contains 13,664,829 evidence rows, which we collapse into organization/alert keys after excluding multi-incident keys, ungraded incidents and conflicting metadata. Organization hashes separate fitting/tuning/test (209/68/77 organizations), prior relational confirmation (1,026) and current confirmation (1,043; 217,189 alerts). The current cohort retains 121,630 incidents after scanning 2,770,301 evidence rows; curation details appear in Appendix Table~\ref{tab:cohorts}. Evaluation organizations contribute no fitting or policy-selection labels, although all cohorts share one corpus and have incomplete incident footprints.
Released UTC days define queues despite timestamp noise. Each method selects exactly $\min(k,n_{o,d})$ alerts at caps 5/10/20, with ten primary. Period recall deduplicates incidents across days. Incident Recall ($R_k$) and Repeated-Incident Recall ($R_k^{\rm rep}$) average 441 and 130 eligible organizations; Inherited-Label Precision ($P_k$) and Repeated-Selection Fraction ($\mathrm{Rep.}_k$) average all 1,043, as defined in Section~\ref{sec:metrics}. Only 29/8 tuning organizations support the recall endpoints. Across 6,568 queues, caps bind on 36.68/24.82/16.02\%, so high recall partly reflects uncapped queues.

Table~\ref{tab:mainresults} compares ranking, MMR~\cite{carbonell1998mmr}, Facility Location~\cite{lin2011submodular}, DPP-MAP~\cite{chen2018dpp}, Max-Sum~\cite{borodin2017maxsum}, k-center~\cite{gonzalez1985} and SEF-DG using shared relevance scores, metadata embeddings and review caps. The base predictor uses 128 hashed metadata features and log evidence-type count; identifiers, grades, remediation actions and verdicts are excluded from predictive inputs. Observable entity overlaps and selected-set comparisons supply the DG state. Appendix~\ref{app:features} specifies transformations and defaults.
Historical tuning considers two gain-training weights and four positive mixture weights, plus the original-MMR fallback. Policies are ranked by incident recall, repeated recall, precision and registered order. Uniform gain weighting is selected throughout, with mixtures .75/.25/.75 at caps 5/10/20. The four supplemental families were chosen after cohort inspection, with parameters selected only on historical tuning organizations and frozen before evaluation. They implement embedding coverage, determinantal diversity, pairwise diversification and farthest-first coverage, respectively; Appendix~\ref{app:external20} gives their objectives. These alert-feature adaptations use no deployed incident-label feedback and do not reproduce full original pipelines. Different parameter banks limit claims of equal tuning opportunity or independent confirmation.

\subsection{Results and Paired Uncertainty}

\begin{figure}[!htb]\centering
\includegraphics[width=.94\textwidth]{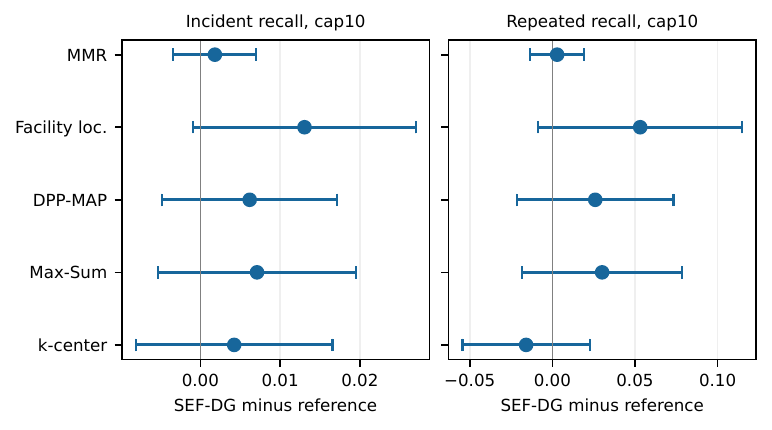}
\caption{Primary-cap DG-minus-reference differences, simultaneous 95\% intervals over 30 contrasts. Positive favors DG. All displayed intervals cross zero; k-center has higher repeated-recall point estimate.}\label{fig:paired}
\end{figure}

Next, we checked that at ten reviews, DG incident recall is .8872 versus MMR's .8854; repeated recall is .9245 versus .9216 (+.18/+.29 percentage points). K-center has higher repeated recall (.9404), while MMR/DPP exceed DG incident recall at five. There is no uniform point-estimate dominance.
Figure~\ref{fig:paired} shows organization-paired Student intervals with a 30-contrast Bonferroni family (five references, three caps, two endpoints). DG-minus-MMR intervals at ten are [-.003392,.007029] incident and [-.013496,.019281] repeated recall. Only cap-twenty incident recall versus Facility Location excludes zero: +.01141 [.00008,.02273], a narrow exploratory result. No MMR contrast establishes superiority, equivalence or noninferiority. Shared campaigns may violate the Student approximation; correction does not cover unlimited research attempts or restore prospective independence.

\begin{table}[!htb]\centering\small
\caption{Primary-cap SEF-DG minus each external reference: difference [simultaneous 95\% interval]. The family contains 30 contrasts; all displayed intervals include zero.}\label{tab:paired}
\begin{adjustbox}{max width=\linewidth}
\begin{tabular}{lrr}\toprule
Reference & DG difference in $R_{10}$ [CI] & DG difference in $R^{\rm rep}_{10}$ [CI]\\\midrule
MMR~\cite{carbonell1998mmr} & +0.0018 [-0.0034, 0.0070] & +0.0029 [-0.0135, 0.0193]\\
Facility Location~\cite{lin2011submodular} & +0.0131 [-0.0009, 0.0270] & +0.0532 [-0.0086, 0.1149]\\
DPP-MAP~\cite{chen2018dpp} & +0.0062 [-0.0048, 0.0172] & +0.0260 [-0.0214, 0.0733]\\
Max-Sum~\cite{borodin2017maxsum} & +0.0071 [-0.0053, 0.0195] & +0.0301 [-0.0184, 0.0786]\\
k-center greedy~\cite{gonzalez1985} & +0.0042 [-0.0081, 0.0166] & -0.0159 [-0.0544, 0.0226]\\
\bottomrule\end{tabular}
\end{adjustbox}

\end{table}

The cap changes the allocation problem. At five, original MMR incident recall is .8177 versus DG's .8109; at twenty, DG is .9385 versus .9355. More available slots make near-duplicate selection less costly, while a small cap amplifies each mistaken redundancy discount. These comparisons describe this sample and do not identify a causal mechanism. Precision inherits incident grades; similar precision does not imply identical reviewed incidents or independently verified forensic correctness.

\subsection{State Controls and Reproducibility}
We next see that gain-score MMR obtains .8702 incident/.8458 repeated recall at ten. A post-hoc ablation keeps the chosen DG model, mixture and updating MMR, but predicts learned gain at empty state throughout. Without refitting or selecting settings it obtains .8793/.8999; restoring state adds .00793/.02465. This descriptive result supports context but is outside the original inferential family. Internal PC/RPC incident recalls are .8745/.8720.
The gain-score control has its own historical MMR weight and combination rule, so it does not isolate state by itself. The matched empty-state ablation leaves the reference component's redundancy updates active; only the learned prediction stays static. Its estimates are descriptive rather than another corrected significance claim.

Earlier original-test PC/MMR recall was .8369/.8417; prior relational RPC/MMR recall was .8513/.8782, with all six corrected relational contrasts negative. These failed improvements remain in released records and are not pooled here. Validation recomputes 34,419 outcome rows, matched counts and 30 expanded intervals. Single-thread evaluation takes 223.7 seconds plus 101.6 seconds for the supplement, excluding training, acquisition and ablation. 
The earlier relational confirmation uses 1,026 different organizations and 208,428 alerts. Its failures remain in Appendix~\ref{app:history}, together with the original 77-organization test. They motivated a different target but do not supply fitting or tuning labels for DG. Current inference uses organization-level pairing, not millions of evidence rows as independent trials. Source overlap and shared campaigns remain limitations even with zero organization overlap.
Review-count matching does not establish equal analyst effort; no interactive adjudication or measured response-time outcome is available in this retrospective batch.
The GUIDE outcomes evaluate realized period-level discovery rather than directly verify the conditional-error assumptions of Theorems~\ref{thm:gain} and~\ref{thm:support}. Daily selection state resets while period recall deduplicates across days, so the two utilities have different scopes. The released algebra checks verify finite coverage identities and the stated bounds, not the deployed model's uniform marginal error. Consequently, neither the small empirical recall differences nor fallback availability can be substituted for a future noninferiority certificate.
\subsection{Controlled Validation of the Theoretical Results}\label{sec:theory-validation}
We first test Theorems~\ref{thm:coverage}--\ref{thm:support} on synthetic finite conditional distributions, without using GUIDE outcomes to choose settings. We generate 100 queues (seeds 32000--32099), each with ten alerts, five possible incident identities, a cap of three and 32 latent worlds. Worlds share latent grade probabilities and allow alert-to-incident assignments to vary, so alert grades and memberships need not be independent. Dirichlet world weights define an explicit conditional distribution. We enumerate all $2^{10}$ selected sets to compute $f$, and all 176 sets of size at most three to obtain exact optima. This is an oracle diagnostic of the theoretical mechanism, not a new trained SEF-DG benchmark.

\smallskip
\noindent\textbf{Coverage structure (Theorem~\ref{thm:coverage}).}
For every state and available alert we independently compute the coverage difference and the weighted historical target $\mathbb E(Z_i(S)\mid X)$. Across 512,000 comparisons, the maximum discrepancy is $1.09\times10^{-15}$. All marginals are nonnegative; 2,304,000 one-element diminishing-return comparisons have maximum violation $1.34\times10^{-15}$. These numerical checks agree with the exact coverage identity and submodularity, up to floating-point precision. They do not show that the deployed summary or fitted model recovers those marginals.

\smallskip
\noindent\textbf{Marginal error (Theorem~\ref{thm:gain}).}
At each greedy step we replace the oracle marginal by $a_i(S)=\operatorname{clip}_{[0,1]}(d_i(S)+\epsilon u_{t,i})$, with fixed uniform perturbations $u_{t,i}\in[-1,1]$ reused across amplitudes. We use the direct-gain case $\lambda=1$, and compute the actual maximum queried error $\eta$ on each trajectory. Table~\ref{tab:theory-validation} reports achieved utility and the raw lower bound, each divided by the exact optimum and then averaged over queues. Increasing perturbation reduces mean utility from .9918 to .9260 of optimum; the bound becomes nonpositive at the largest amplitude. Thus the error term can be conservative and vacuous even when utility remains high. This diagnostic uses known errors, unlike the unknown uniform error of the GUIDE model.

\begin{table}[!htb]\centering\small
\caption{Controlled marginal-error diagnostic, full support and $T=f$. Means over 100 synthetic queues; these are expected coverage ratios, not GUIDE recall. Negative raw bounds are valid but uninformative.}\label{tab:theory-validation}
\begin{tabular}{lrrr}\toprule
Injected $\epsilon$ & Achieved / optimum & Bound / optimum & Positive bounds\\\midrule
0 & .9918 & .7037 & 100\%\\
.05 & .9834 & .5196 & 100\%\\
.15 & .9500 & .1521 & 95\%\\
.30 & .9260 & $-.3967$ & 0\%\\\bottomrule
\end{tabular}
\end{table}

\smallskip
\noindent\textbf{Support and target mismatch (Theorem~\ref{thm:support}).}
We remove zero, two or four alerts using nested random supports, and define $T$ by reweighting incident contributions with $1+\rho v_c$, where $v_c\in[-1,1]$ and $\rho\in\{0,.25,.5\}$. We calculate $\Gamma_k$ from omitted-alert positive probabilities and the exact $\delta=\max_{|S|\le k}|T(S)-f(S)|$. With no injected error or mismatch, removing zero/two/four alerts gives .9918/.9639/.9246 of the full-support optimum; even the restricted optimum falls to 1/.9714/.9314. With full support and no injected error, increasing $\rho$ gives target-utility ratios .9918/.9785/.9475, with bounds .7037/.5271/.3545. Figure~\ref{fig:theory-validation} displays the separate effects. Across the complete $100\times4\times3\times3=3,600$ error/support/target combinations, no inequality is violated at tolerance $10^{-10}$; minimum raw slack is .2934 coverage units. The combinations share queues and are diagnostic checks, not independent significance tests.

These experiments numerically check the stated relationships under explicit distributions and known errors. They neither certify the fitted SEF-DG model's uniform error nor resolve the mismatch between daily conditional utility and period-level GUIDE recall.

\paragraph{Early review under dispersed evidence (Theorem~\ref{thm:early}).}
We simulate four entities and five review opportunities, one per minute starting at onset. Each rule contributes independent Gaussian evidence of unit variance, with mean 0.7 for the affected entity and zero for each competitor. For each $m$ we draw 100,000 independent episodes (seed 41004), sampling the Gaussian sums directly and applying both budgets to the same rankings. Each pairwise score gap has mean $0.7m$ and variance $2m$, giving $\mu=0.7$ and $\sigma^2=2$ in Theorem~\ref{thm:early}. Reviews reveal the incident immediately. Fresh draws each minute preserve this gap distribution conditional on earlier misses. Thus the experiment checks both the single-review and repeated-review predictions.

At one review per minute, increasing the rule count from four to sixteen reduced the observed first miss rate from .32624 to .05972 and tightened its upper bound from 1 to .4226 (Table~\ref{tab:earlybound}). At sixteen rules, doubling the budget further reduced the miss rate to .00995. No episode in that setting missed all three reviews, which leaves a one-sided 95\% binomial upper limit of approximately .000030 for that probability. All six empirical rates and delays fell below their respective bounds. The bounds can be loose: at eight rules and one review, the theorem still permits a first miss probability of one. The following experiment examines whether observable Frequency, SNR and Entropy scores bring review forward in a count stream with heterogeneous backgrounds.

\FloatBarrier

\subsection{When do dispersed weak signals first reach review?}
We generated 500 paired streams with one affected entity among 16. For each entity, a background rate drawn uniformly from $[0.1,0.9]$ generates independent Poisson counts for four rules each minute. After ten clean calibration minutes, each rule at the affected entity receives an independent additional activation with probability 0.45 per minute for 15 minutes. Severity is uniform and independent of the injection, modeling attacks invisible to severity ranking. Every minute one entity is reviewed. Discovery requires review of the affected entity in a minute containing an alert there. This entity-level endpoint assumes review reveals the incident.

Frequency (F) sums the last three minutes of counts. SNR (S) subtracts the expected three-minute count estimated from calibration and divides by the square root of that expectation plus one. Entropy (E) measures Shannon entropy across the four recent rule counts after adding 0.25 to each. Each enabled feature is standardized across entities in the current minute and added to severity with unit weight. These are controlled proxies for the original SEF signals. The experiment isolates their ranking contribution under a fixed review budget.

\begin{center}\small
\begin{tabular}{lrrrr}\toprule
F/S/E bits & Found by 5 & Found by 15 & Delay (min) & Lead (min)\\\midrule
000 & 0.312 & 0.650 & 8.89 & 0.00 \\
001 & 0.444 & 0.836 & 6.60 & 2.29 \\
010 & 0.782 & 0.956 & 3.18 & 5.70 \\
011 & 0.834 & 0.982 & 2.63 & 6.26 \\
100 & 0.594 & 0.798 & 5.75 & 3.14 \\
101 & 0.610 & 0.870 & 5.12 & 3.77 \\
110 & 0.796 & 0.978 & 2.96 & 5.93 \\
111 & 0.780 & 0.984 & 2.99 & 5.90 \\

\bottomrule\end{tabular}\end{center}

The columns report discovery in the first five and fifteen review opportunities, onset-relative delay capped at 15, and paired mean minutes gained over severity alone. Adding SNR to Frequency reduces delay from 5.75 to 2.96 minutes. Entropy improves SNR alone to 2.63 minutes, while adding Frequency to that pair raises delay to 2.99. Thus all three features need not improve early ranking together. The simulation favors cross-rule aggregation by construction. Its clean calibration window and known onset permit timing measurements that the GUIDE queue-level outcomes cannot supply. Operational lead time and the timing effect of the learned SEF-DG selector remain open.

\paragraph{Do weak signals improve SEF-DG itself?}\label{app:streamgain}
We trained two streaming versions of the gain model on the same 300 simulated streams and evaluated both alongside MMR on 1,000 independent paired streams. Each stream contains 12 entities and four rules. Three distinct entities each experience a six-minute incident beginning independently in minutes 0--5. Each entity has a background Poisson rate drawn uniformly from $[.08,.42]$ per rule and minute. During an incident each rule independently adds one activation with probability .5. Each active entity--rule pair emits one alert per minute. Its observable relevance mark is a Gaussian draw with standard deviation .22 and mean .50 for an injected activation or .40 otherwise, clipped to $[0,1]$. Incident identities and injection labels enter training targets and evaluation only.

All methods review up to two alerts from the current minute. MMR uses equal relevance and novelty weights and cosine similarity on normalized entity and rule indicators. Both gain models use identical historical MMR prefixes and the target of discovering a positive incident unrepresented in the current selection. The compact streaming state uses relevance, maximum similarity, same-entity count, selection size and relevance times novelty. Both fits use 60 boosting iterations and 15 leaves, and both mix discovery probability and MMR equally. The augmented model alone receives the three-minute entity count (log transformed), its background-normalized excess over the expectation from 12 clean calibration minutes, and entropy across the four rule counts with .25 smoothing. These features include the current arrivals and precede review. This adaptation uses simulated relevance marks and a compact state in place of the GUIDE-trained scoring pipeline.

The basic gain model scored slightly below MMR on recall. Adding the three signals raised recall by 2.80 percentage points (paired 95\% interval 1.97--3.63) and shortened capped delay by .272 minutes (.215--.329) relative to that model. Intervals use independent stream-level differences and a normal approximation conditional on the fitted models. Thus the joint features improved both outcomes at the same review budget in this generator. Theorem~\ref{thm:early} motivates pooling dispersed evidence. Its additive score assumptions require separate verification for a boosted gain model. Operational timing on GUIDE remains unmeasured.

\end{document}